\pdfoutput=1
\documentclass[a4paper,11pt]{article}
\usepackage{jcappub}
\usepackage[T1]{fontenc}
\usepackage{microtype}
\usepackage{booktabs}
\usepackage{bm}
\usepackage{xspace}
\newcommand{\tablecomments}[1]{\par\smallskip
  \noindent\begin{minipage}{\textwidth}\raggedright\footnotesize #1\end{minipage}\par}

\newcommand{\lcdm}{\ensuremath{\Lambda\mathrm{CDM}}\xspace}
\newcommand{\pantheon}{Pantheon$+$\xspace}
\newcommand{\snia}{SN~Ia\xspace}
\newcommand{\crs}{CRS\xspace}
\newcommand{\cddr}{CDDR\xspace}
\newcommand{\milp}{MILP\xspace}
\newcommand{\mb}{\ensuremath{M_B}\xspace}

\title{Breaking the First-Order Degeneracy between Type Ia Supernova Luminosity Evolution and Cosmic Distance-Duality Violations with Compact Radio Sources and Galaxy Clusters}

\author[a,1]{Jian Hu,\note{Corresponding authors.}}
\author[b,1]{Yi Liu,}
\author[c]{Chen Wang,}
\author[d]{Jia Zhao,}
\author[e]{Liangqing Zhu}
\author[f,g,1]{and Jian-Ping Hu}

\affiliation[a]{Institute of Astronomy and Information, Dali University, Dali 671003, China}
\affiliation[b]{Department of Engineering, Dali University, Dali 671003, China}
\affiliation[c]{School of General Education and Foreign Languages, Anhui Institute of Information Technology, Wuhu 241100, China}
\affiliation[d]{Independent Researcher, Water Affairs Bureau of Dali Bai Autonomous Prefecture, Dali, China}
\affiliation[e]{State Grid Zhejiang Electric Power Co., Ltd. Lishui Power Supply Company, Lishui 323050, China}
\affiliation[f]{Ministry of Education Key Laboratory for Nonequilibrium Synthesis and Modulation of Condensed Matter, School of Physics, Xi'an Jiaotong University, Xianning West Road, Xi'an, China}
\affiliation[g]{Key Laboratory of Modern Astronomy and Astrophysics (Nanjing University), Ministry of Education, Xianlin Road, Nanjing, China}

\emailAdd{dg1626002@smail.nju.edu.cn}
\emailAdd{lyly1974@hotmail.com}
\emailAdd{hjp1206@163.com}


\abstract{Standardized Type Ia supernova (\snia) luminosity evolution and cosmic distance-duality relation (\cddr) violations produce nearly collinear trends against purely geometric rulers. Using 87 distinct \pantheon\ supernovae matched without reuse to 50 Very Long Baseline Interferometry compact radio sources (\crs) and 37 Sunyaev--Zel'dovich (SZ)/X-ray galaxy clusters, while retaining the full $87\times 87$ covariance, we show that breaking this first-order degeneracy under a shared redshift basis hinges on the assumed cluster X-ray propagation response rather than merely adding probes. Because standard SZ/plasma scaling gives $D_A^{\rm SZ/X}=\eta_X^2 D_A$, imposing a common optical/X-ray response ($\eta_X=\eta_{\rm opt}$) gives the clusters a first-order sensitivity to the linear duality slope $\eta_0$ opposite in sign to that of the purely geometric \crs, breaking the collinearity with the linear evolution slope $\epsilon_1$ and yielding $\epsilon_1=-0.180_{-0.267}^{+0.279}$~mag and $\eta_0=0.094_{-0.114}^{+0.124}$. By contrast, holding $\eta_X=1$ on the identical 87 pairs restores collinearity and shifts $\epsilon_1$ by $0.631$~mag (to $-0.811$~mag). Relaxing the cross-band relation reopens the evolution--optical duality degeneracy. An independent X-ray slope is constrained by the inter-probe contrast (assuming negligible coherent cluster-scale drift), yet leaves $\epsilon_1$ and optical duality strongly coupled; likewise, marginalizing a continuous power law ($\eta_X=\eta_{\rm opt}^a$) over uniform $a\in[0,1]$ shifts and broadens the $\epsilon_1$ posterior, with the marginal posterior of $a$ concentrating toward lower values under baseline priors mainly through degeneracy-area expansion rather than nuisance-marginalized likelihood-peak gains. The separation persists under exponential duality, demonstrating that it does not rely on optical magnitude curvature, whereas restricting anchors to the overlapping redshift window substantially widens the uncertainty on $\epsilon_1$. Under exact \cddr, the 50 \crs\ give $\epsilon_1=-0.025_{-0.207}^{+0.208}$~mag, and all tested joint models remain compatible with constant \snia\ luminosity and exact \cddr.}

\begin{document}
\maketitle
\flushbottom

\section{Introduction}\label{sec:intro}

The discovery of cosmic acceleration through Type Ia supernovae (\snia)~\cite{Riess1998,Perlmutter1999,Schmidt1998} stands as one of the foundational results of modern observational cosmology. By standardizing \snia\ peak luminosities through empirical light-curve width and color corrections~\cite{Phillips1993,Tripp1998}, cosmologists have constructed a precision relative distance ladder extending to $z \sim 2.3$. In the era of Stage-IV cosmological surveys---including the Dark Energy Spectroscopic Instrument (DESI)~\cite{Adame2024}, the Vera C. Rubin Observatory~\cite{Ivezic2019}, and the Nancy Grace Roman Space Telescope~\cite{Spergel2015,Hounsell2018}---attention has focused on testing whether dark energy evolves with cosmic time.

Recent analyses combining DESI baryon acoustic oscillations (BAO)~\cite{Eisenstein2005} with cosmic microwave background (CMB) and \snia\ compilations have reported hints of dynamical dark energy, with the inferred preference depending on the specific supernova compilation employed~\cite{Adame2024,Huang2025,Wang2026}. In particular, Huang et al.~\cite{Huang2025} and Wang and Wang~\cite{Wang2026} showed that low-redshift systematics and variations across supernova datasets can substantially affect the inferred $(w_0, w_a)$ contours, underscoring the concern that subtle redshift-dependent drifts in the standardized absolute magnitude (\mb) could mimic or obscure dark-energy evolution.

A central premise of \snia\ cosmography is that the standardized \mb\ remains invariant with look-back time after empirical standardization. However, observational studies have identified residual correlations between standardized supernova luminosities and host-galaxy properties, including stellar mass~\cite{Kelly2010,Sullivan2010} and stellar-population age~\cite{Rose2019}. Kang et al.~\cite{Kang2020} reported spectroscopic evidence that \snia\ luminosity correlates with host stellar-population age at a slope of approximately $-0.051 \pm 0.022$~mag~Gyr$^{-1}$. Because median progenitor ages decrease by $\sim 5.3$~Gyr between $z = 0$ and $z = 1$~\cite{Childress2014}, an unmitigated age dependence could introduce a cumulative drift in the Hubble diagram. Conversely, analyzing the DES-SN5YR sample, Wiseman et al.~\cite{Wiseman2026} argued that once standard host-mass corrections are applied, residual age-driven biases are statistically insignificant.

Testing for secular \mb\ drift independently of parametric dark-energy models requires comparing supernovae against geometric distance indicators with distinct astrophysical and calibration systematics. While Das et al.~\cite{Das2026} and Staicova~\cite{Staicova2026} recently constrained and reconstructed \snia\ absolute-magnitude evolution using BAO and supernova compilations, BAO distances are anchored to the early-universe sound horizon at the baryon drag epoch ($r_d$). A complementary late-universe approach compares supernovae against standard rulers calibrated independently of early-universe physics, such as the milliarcsecond compact structure of intermediate-luminosity radio quasars measured with Very Long Baseline Interferometry (VLBI)~\cite{Cao2017} and galaxy-cluster distances derived from combined Sunyaev--Zel'dovich (SZ) and X-ray surface-brightness observations~\cite{Bonamente2006}.

The Etherington cosmic distance-duality relation (CDDR)~\cite{Etherington1933,Ellis2007}, $D_L = D_A (1+z)^2$, links luminosity distances $D_L$ to angular-diameter distances $D_A$ in any metric theory of gravity where photons propagate along null geodesics and photon number is conserved. Comparisons with geometric angular-diameter distance indicators at matching redshifts constrain luminosity evolution when duality is held fixed, or test distance duality when standardized \snia\ luminosity is assumed invariant~\cite{Holanda2010,Liao2016,Qi2019,Zheng2020,Kumar2022,Xie2026}. If both departures are allowed simultaneously under a shared redshift basis, however, any purely geometric ruler constrains only a single first-order combination of their redshift slopes near the duality null. Our earlier cluster study~\cite{Hu2026Cluster} jointly fitted linear \snia\ evolution and duality departures using 38 galaxy clusters paired with \pantheon\ (alongside a four-point DESI BAO extension), but inserted the reported cluster distances directly into the optical distance-duality transformation.

In this paper, we establish the physical and observational conditions under which combining VLBI compact radio sources (\crs) and SZ/X-ray galaxy clusters (GC) within a unified \pantheon\ supernova likelihood can separate \snia\ luminosity evolution from distance-duality violations. Here, we explicitly contrast that optical-only prescription against the SZ/X-ray cluster propagation scaling~\cite{Uzan2004,Holanda2012AA,Holanda2012} on an identical non-reusing 87-pair sample constructed with the two-stage lexicographic Mixed-Integer Linear Programming (\milp) framework (\texttt{CosmoMatcher} v1.4.3~\cite{Hu2026Curvature,Hu2026Anisotropy,Hu2026Matcher}; see appendix~\ref{app:lineage} for the methodological lineage~\cite{Zhou2021Distance,Hu2023Lens,Hu2023Magnitude}), building upon earlier suggestions to combine radio quasars with lower-redshift clusters in CDDR tests~\cite{LiLin2018}. Using this unified 87-pair assignment with the full cross-probe \pantheon\ covariance, we quantify how multiprobe identifiability depends on the cluster X-ray propagation response, the functional form of the duality law, and the redshift baseline. Beyond contrasting the common and optical-only response endpoints, we map continuous response exponents $\eta_X = \eta_{\rm opt}^a$, test an independent X-ray duality parameter $\eta_X = 1 + D_X z$, separate nuisance-marginalized peak changes from two-dimensional degeneracy-area expansion, evaluate both the $3\times 3$ matrix of constant/linear/logarithmic laws and an exact-degeneracy exponential duality law, and perform calibration, radio-error, cluster-drift, posterior predictive, and injection--recovery checks.

This paper is organized as follows: Section~\ref{sec:data} describes the datasets, global matching, covariance, and error budgets. Section~\ref{sec:response} introduces the response hypotheses and inference framework. Section~\ref{sec:results} presents the joint constraints and cluster-response tests. Section~\ref{sec:robustness} reports the sensitivity and validation checks. Section~\ref{sec:discussion} discusses the physical interpretation and limitations. Finally, we summarize our main conclusions in section \ref{sec:conclusion}.

\section{Data, Matching, and Error Budgets}\label{sec:data}

\subsection{Supernovae and Two Distance Observables}
For standard candles, we use the \pantheon\ compilation of 1701 bias-corrected light-curve records (1550 SNe in the published compilation) together with the official $1701\times 1701$ statistical-plus-systematic ($\mathrm{STAT}+\mathrm{SYS}$) covariance matrix $\mathbf{C}_{\rm SN}$~\cite{Scolnic2022,Brout2022}. Candidate matching operates on the catalog records subject to a global uniqueness constraint on both the catalog row index and the catalog supernova identifier (\texttt{CID}); the local table contains 1543 distinct \texttt{CID} labels. The joint selection contains 87 distinct rows and 87 distinct \texttt{CID} labels, using \texttt{CID} as the operational identity constraint. A coordinate cross-check finds no coincident selected entries; the minimum pairwise angular separation is $10.09$~arcsec. Because shared calibration, light-curve model, and astrophysical systematics couple distinct supernovae in $\mathbf{C}_{\rm SN}$, we retain all off-diagonal covariance blocks---including the cross-covariance between cluster-paired and radio-paired supernovae---throughout our analysis.

The high-redshift standard-ruler sample consists of 120 intermediate-luminosity compact radio sources (\crs) compiled from VLBI surveys by Cao et al.~\cite{Cao2017}. The 120-source catalog spans anchor redshifts $0.462 \le z_{\rm anchor} \le 2.730$; the 50 CRS selected in our joint assignment span $0.462 \le z_{\rm anchor} \le 2.198$ (with paired supernova Hubble-diagram redshifts spanning $0.462 \le z_{\rm SN} \le 2.261$). Their observed milliarcsecond angular sizes $\theta_{\rm obs}$ provide geometric angular-diameter distances $D_A^{\rm CRS}(z) = l_m / \theta_{\rm obs}(z)$ (with standard unit conversion), calibrated via the characteristic intrinsic linear size $l_m = 11.03 \pm 0.25$~pc determined by Cao et al.~\cite{Cao2017} from low-redshift cosmic chronometers. Following the error-budget prescription of Cao et al.~\cite{Cao2017}, we combine the tabulated interferometric measurement uncertainty $d\theta_i$ in quadrature with a fixed $10\%$ fractional angular-size uncertainty floor ($f = 0.10$) to account for intrinsic morphological dispersion.

The lower-redshift galaxy-cluster (GC) sample comprises 38 clusters spanning $0.142 \le z_{\rm anchor} \le 0.890$ (the 37 selected clusters span $0.142 \le z_{\rm anchor} \le 0.826$, paired with supernovae spanning $0.141 \le z_{\rm SN} \le 0.789$) with angular-diameter distance estimates derived from joint Sunyaev--Zel'dovich effect and X-ray surface-brightness observations under a spherical hydrostatic-equilibrium model with radial temperature structure and a double-$\beta$ gas-density profile (simplified for some clusters) by Bonamente et al.~\cite{Bonamente2006}. We verified all 38 cluster redshifts against Table~1 and the central distances and asymmetric $+1\sigma/-1\sigma$ statistical uncertainties against Table~2 of Bonamente et al.~\cite{Bonamente2006}, converting tabulated distances from Gpc to Mpc prior to forming distance moduli. Because SZ/X-ray cluster distances are inferred from surface-brightness and Compton-$y$ observables rather than purely geometric angles, their inferred distance scale depends on photon propagation in the X-ray and microwave bands as well as intracluster gas assumptions.

\subsection{Unified Global Assignment for All 158 Anchors}\label{sec:matching}
To prevent two probes from reusing the same supernova information, all 38 galaxy clusters and 120 compact radio sources (158 anchors in total) enter a single bipartite candidate graph against the 1701 \pantheon\ light-curve records. For anchor $i$ at redshift $z_i$ and supernova record $j$ at Hubble-diagram redshift $z_j$, we require the dimensionless comoving-distance mismatch to satisfy
\begin{equation}
r_{ij}=\frac{|D_C^{\rm fid}(z_j)-D_C^{\rm fid}(z_i)|}{D_C^{\rm fid}(z_i)}\leq0.05 ,
\label{eq:window}
\end{equation}
where $D_C^{\rm fid}(z) = (c/H_0)\int_0^z \mathrm{d}u/E(u)$ is evaluated in a fiducial flat \lcdm\ background with $\Omega_m=0.30$, and the constant $c/H_0$ cancels identically in $r_{ij}$. Using \texttt{CosmoMatcher} v1.4.3 (\url{https://github.com/HUJIAN0000/CosmoMatcher/releases/tag/v1.4.3})~\cite{Hu2026Anisotropy,Hu2026Matcher}, we solve the two-stage lexicographic binary \milp\ assignment inherited from Hu et al.~\cite{Hu2026Curvature}: Stage~1 maximizes the total matched cardinality $N = \sum_{i,j} x_{ij}$ subject to using each anchor at most once and at most one light-curve record per unique supernova \texttt{CID}, and Stage~2 minimizes the cumulative squared fractional distance mismatch $\sum_{i,j} r_{ij}^2 x_{ij}$ at fixed $N = N_{\max}$. Ties within an objective tolerance of $10^{-12}$ are resolved deterministically by catalog order.

Across the 158 anchors and 1701 supernova rows, the admission condition $r_{ij} \le 0.05$ defines 3200 candidate edges. Both optimization stages are solved via the HiGHS solver in \texttt{SciPy}~\cite{Virtanen2020} and terminate with optimal status and zero relative MIP gap. An independent 87-vertex cover of all 3200 edges and an independent bipartite assignment verification confirm that the certified global maximum cardinality is $N_{\max} = 87$ pairs with minimum cumulative squared cost $\sum r_{ij}^2 = 0.00869390$. This primary globally optimal sample comprises 37 galaxy clusters and 50 compact radio sources (hereafter 37GC+50CRS; enforcing row-only uniqueness yields the identical 87 pairs). Single-probe analyses of the 50 CRS or 37 GC subsets use the corresponding rows of this unified assignment without rematching.

\begin{figure}[tbp]\centering
\includegraphics[width=.95\textwidth]{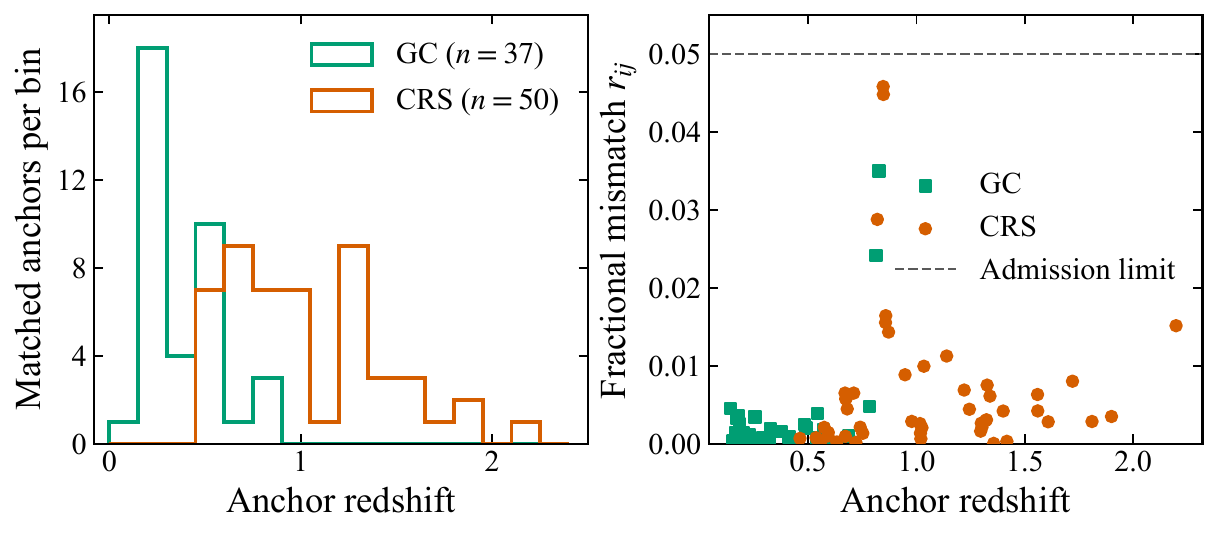}
\caption{The unified 87-pair assignment (37GC+50CRS). Left: redshift histograms of the matched galaxy-cluster and compact-radio-source anchors. Right: distribution of the fractional comoving-distance mismatch $r_{ij}$; the horizontal dashed line marks the $r_{ij} \le 0.05$ graph admission threshold. Full candidate-edge and matched-pair tables accompany the data release.}\label{fig:assignment}
\end{figure}

Because 11 anchors compete locally for 10 admissible supernova \texttt{CID}s around $z \approx 0.8$--$0.9$, the unconstrained global optimum omits one high-redshift cluster (\texttt{CL~J1226.9+3332} at $z=0.890$). We therefore also construct a complete-cluster alternative assignment by requiring all 38 clusters to be matched first within the $N_{\max}=87$ cardinality constraint. This 38GC+49CRS assignment retains the exact same 87 supernova records and leaves 86 pairings unchanged; the single remaining supernova (\texttt{Manipogo}) is reassigned from radio source \texttt{P~1252+11} ($z=0.871$) to cluster \texttt{CL~J1226.9+3332} ($z=0.890$), increasing the cumulative squared mismatch to $0.00941662$ ($8.313\%$ larger geometric matching cost than the unconstrained optimum). We evaluate both the 37GC+50CRS and 38GC+49CRS assignments to quantify sample-composition sensitivity without selecting between them based on parameter proximity to zero. Figure~\ref{fig:assignment} illustrates the redshift and fractional-mismatch distributions of the primary 87-pair assignment.

\subsection{Covariance Extraction and Finite-Redshift Transport}
Let $\mathbf{P}$ denote the permutation-selection matrix that extracts the matched supernova rows in the order of the 87-element residual vector. We extract the aligned supernova covariance $\mathbf{P}\mathbf{C}_{\rm SN}\mathbf{P}^T$, retaining all off-diagonal correlations within and between the GC and CRS blocks. Because the public \pantheon\ covariance text file exhibits minor rounding asymmetry at the level of $\max|\mathbf{C}_{\rm SN}-\mathbf{C}_{\rm SN}^T| = 3\times 10^{-8}$~mag$^2$, we apply the standard symmetrization $(\mathbf{C}+\mathbf{C}^T)/2$ after extraction.

Because a $5\%$ comoving-distance window permits small but non-zero redshift differences between paired anchors and supernovae (median $|\Delta z| = 0.00121$ across all 87 pairs; median $0.00028$ and maximum $0.03672$ for the 37 clusters; median $0.00520$ and maximum $0.06337$ for the 50 CRS), we subtract the signed deterministic fiducial distance-modulus transport correction
\begin{equation}
T_i=5\log_{10}\frac{D_L^{\rm fid}(z_{{\rm SN},i})}
                         {D_L^{\rm fid}(z_{{\rm anchor},i})},
\end{equation}
where $D_L^{\rm fid}(z) = (1+z)D_C^{\rm fid}(z)$ is evaluated in the same flat \lcdm\ ($\Omega_m=0.30$) reference background using the \pantheon\ Hubble-diagram redshift $z_{\rm HD}$. Replacing the supernova $(1+z_{\rm HD})$ factor with the heliocentric $(1+z_{\rm HEL})$ factor shifts individual distance moduli by at most $0.0025$~mag and changes the baseline $\epsilon_1$ median by $<0.001$~mag (section~\ref{sec:cal_radio}). In the forward model, supernova luminosity evolution and optical distance-duality factors are evaluated at $z_{{\rm SN},i}$, whereas the X-ray cluster duality response is evaluated at $z_{{\rm GC},i}$. Repeating the full bipartite assignment and transport calculation with $\Omega_m=0.20$ and $0.40$ retains the exact same 87 anchor--supernova row pairs, shifting each endpoint evolution median by less than $0.004$~mag relative to its baseline integration and confirming insensitivity to smooth variations in the fiducial distance law across the matching window.

\subsection{Cluster and Radio Uncertainty Modeling}\label{sec:errors}
Table~2 of Bonamente et al.~\cite{Bonamente2006} reports asymmetric $+1\sigma/-1\sigma$ statistical distance uncertainties from X-ray photon statistics and SZ profile modeling, while their section~3.3 (Table~3) separately tabulates additional random and systematic fractional distance uncertainties. Following Bonamente et al.~\cite{Bonamente2006}, we include the six cluster-to-cluster random fractional error contributions---Galactic $N_{\rm H}$ ($1\%$), cluster asphericity ($15\%$), SZ point-source contamination ($8\%$), kinetic SZ ($8\%$), CMB anisotropy ($2\%$), and X-ray background ($2\%$)---whose quadrature sum is $f_{\rm rand} = 19.026\%$, propagating as an independent diagonal distance-modulus variance $(K f_{\rm rand})^2$ with $K = 5/\ln 10 \approx 2.1715$. We also test omitting this additional $19.026\%$ random budget as a sensitivity control.

For common cluster scale systematics (X-ray absolute flux calibration, electron temperature calibration, and SZ calibration, which combine in quadrature to $12.052\%$ in Table~3 of Bonamente et al.~\cite{Bonamente2006}), we introduce a global fractional distance-scale offset parameter $\delta_{\rm cal,GC}$ shared by all clusters, with a zero-centered Gaussian prior $\mathcal{N}(0, 0.12052^2)$ truncated at $\delta_{\rm cal,GC} > -1$. In our sensitivity controls, we also test tighter ($6\%$) and wider ($24\%$) cluster calibration priors. No separate one-sided radio-halo systematic term ($+3\%$ in Table~3 of Bonamente et al.~\cite{Bonamente2006}) is added to the baseline seven-parameter model.

To treat the asymmetric statistical distance errors $+\sigma_{D,i,+}$ and $-\sigma_{D,i,-}$ reported in Table~2 of Bonamente et al.~\cite{Bonamente2006}, we first define the catalog reference modulus
\[
\mu_{{\rm SZ/X},i}^{\rm cat}
=5\log_{10}\!\left[\frac{D_{A,i}^{\rm SZ/X,cat}(1+z_{{\rm GC},i})^2}{1\,{\rm Mpc}}\right]+25,
\]
where $D_{A,i}^{\rm SZ/X,cat}$ is the reported cluster distance. This reference modulus is constructed from the SZ/X-ray catalog; it is not a direct measurement of the optical luminosity distance when distance duality is allowed to vary. Here $\mu_{{\rm SZ/X},i}^{\rm latent}$ denotes the SZ/X-ray reference modulus estimated by the catalog value, before the separately modeled common calibration offset. The statistical measurement offset is $\delta\mu_i = \mu_{{\rm SZ/X},i}^{\rm latent} - \mu_{{\rm SZ/X},i}^{\rm cat}$. The physical optical/X-ray response and common calibration terms are modeled separately in eq.~(\ref{eq:gcmean}). The logarithmic endpoint scales are
\begin{align}
\sigma_{\mu,i,+}&=K\ln(1+\sigma_{D,i,+}/D_i),\nonumber\\
\sigma_{\mu,i,-}&=-K\ln(1-\sigma_{D,i,-}/D_i).
\label{eq:logwidths}\end{align}
In our baseline hierarchical model, each latent offset $\delta\mu_i$ is assigned the two-piece Gaussian density
\begin{equation}
p(\delta\mu_i)=
\begin{cases}
\dfrac{\exp[-\delta\mu_i^2/(2\sigma_{\mu,i,-}^2)]}
{\sqrt{2\pi}\sigma_{\mu,i,-}},&\delta\mu_i<0,\\[8pt]
\dfrac{\exp[-\delta\mu_i^2/(2\sigma_{\mu,i,+}^2)]}
{\sqrt{2\pi}\sigma_{\mu,i,+}},&\delta\mu_i\geq0 ,
\end{cases}\label{eq:latent}
\end{equation}
which places equal probability mass ($0.5$) on either side of zero so that $\delta\mu_i = 0$ corresponds to the median of the measurement distribution. The sampler updates these 37 latent offsets together with the global parameters; reported global posteriors marginalize over them. Their statistical variance is not also added to the diagonal covariance. Eq.~(\ref{eq:latent}) is an equal-mass half-Gaussian proxy for the catalog distance uncertainties, generally discontinuous at zero, rather than a reconstruction of the raw SZ/X-ray likelihood. In section~\ref{sec:asymmetric}, we compare this normalized latent-offset model against the residual-sign-selected piecewise covariance conventions used in earlier cluster studies.

Finally, to account for unmodeled source-to-source astrophysical scatter beyond the nominal error budgets, we include two independent non-negative empirical residual dispersion parameters, $s_{\rm CRS}$ and $s_{\rm GC}$ (in magnitudes), added in quadrature to the CRS and GC diagonal blocks, respectively. For the radio block, the baseline diagonal measurement variance is $K^2[(d\theta_i/\theta_{\mathrm{obs},i})^2 + 0.10^2] + s_{\rm CRS}^2$. Because 5 of the 50 matched CRS have fractional angular-size uncertainties exceeding $20\%$---most notably the radio quasars \texttt{GC~0237+04} ($d\theta/\theta = 75\%$) and \texttt{P~1327-311} ($197\%$), where first-order error propagation breaks down---we explicitly test a positive lognormal angular-size proxy and source-exclusion controls in section~\ref{sec:cal_radio}.

\section{Response Hypotheses and Inference}\label{sec:response}

\subsection{Optical and Cluster Response Functions}
We define the optical distance-duality factor $\eta_{\rm opt}(z)$ and linear \snia\ absolute-magnitude evolution as
\begin{equation}
\eta_{\rm opt}(z)=\frac{D_{L,{\rm opt}}(z)}{D_A(z)(1+z)^2},\qquad
M_B(z)=M_B^0+\epsilon_1z .
\end{equation}
For SZ/X-ray galaxy clusters, the X-ray surface brightness contains the geometric factor $D_A^2/D_{L,X}^2$ multiplying the line-of-sight emissivity integral. For a given physical gas distribution and standard SZ/CMB relations, thermal SZ Compton-$y$ is invariant under cosmological surface-brightness dimming. Combining these observables yields an apparent angular-diameter distance that scales with the X-ray distance-duality factor $\eta_X(z) \equiv D_{L,X}(z)/[D_A(z)(1+z)^2]$ as~\cite{Uzan2004,Holanda2012AA,Holanda2012}
\begin{equation}
D_A^{\rm SZ/X}(z)=\eta_X^2(z)\,D_A(z).\label{eq:clusterresponse}
\end{equation}
Note that Uzan et al.~\cite{Uzan2004} define their duality parameter as the reciprocal $D_A(1+z)^2/D_L$, which is converted to our convention in eq.~(\ref{eq:clusterresponse}).

To isolate how the cluster propagation response governs joint identifiability, we first evaluate two limiting phenomenological hypotheses on the exact same matched data:
\begin{align}
\mathcal H_{\rm C}:&\quad\eta_{\rm opt}(z)=\eta_X(z)=1+\eta_0z,\nonumber\\
\mathcal H_{\rm O}:&\quad\eta_{\rm opt}(z)=1+\eta_0z,\quad\eta_X(z)=1 .
\end{align}
Hypothesis $\mathcal H_{\rm C}$ (common response) represents scenarios in which optical and X-ray distance-duality factors are affected equally while standard SZ/CMB and intracluster-plasma relations remain valid. Hypothesis $\mathcal H_{\rm O}$ (optical-only response) holds the X-ray cluster response fixed ($\eta_X = 1$) while allowing an optical duality departure, as would occur for frequency-dependent optical attenuation whose impact on X-ray surface brightness and microwave SZ decrements is negligible. More generally, in microphysical models such as axion--photon mixing or non-minimal electromagnetic scalar couplings~\cite{Bassett2004,Hees2014,Vavrycuk2020}, wavelength-dependent conversion or accompanying modifications to the CMB temperature--redshift scaling~\cite{Avgoustidis2012} can alter the net scaling relating $D_A^{\rm SZ/X}$ to $\eta_{\rm opt}$~\cite{Uzan2004,Holanda2012AA,Holanda2012}; in section~\ref{sec:scan} we test both a continuous effective power-law exponent connecting $\mathcal H_{\rm O}$ and $\mathcal H_{\rm C}$ and a fully decoupled X-ray duality slope $\eta_X(z)=1+D_X z$.

After subtracting the baseline geometric reference modulus and the signed transport correction $T_i$ from the standardized supernova apparent magnitude $m_{B,i}^{\rm corr}$, the model mean for a radio-paired supernova is
\begin{equation}
y_i=M_B^0+\epsilon_1z_{{\rm SN},i}+u_R+
K\ln\eta_{\rm opt}(z_{{\rm SN},i})+\mathrm{noise},
\label{eq:crsmean}\end{equation}
where $u_R = K\ln(l_m/11.03\,{\rm pc})$. For a cluster-paired supernova, using $D_A^{\rm SZ/X} = \eta_X^2 D_A$ in the catalog reference modulus $\mu_{{\rm SZ/X},i}^{\rm cat}$ defined in section~\ref{sec:errors} introduces $-2K\ln\eta_X(z_{{\rm GC},i})$ into the residual mean:
\begin{align}
y_i={}&M_B^0+\epsilon_1z_{{\rm SN},i}+g_C+\delta\mu_i\nonumber\\
&+K\ln\eta_{\rm opt}(z_{{\rm SN},i})
-2K\ln\eta_X(z_{{\rm GC},i})+\mathrm{noise},
\label{eq:gcmean}\end{align}
where $g_C = K\ln(1+\delta_{\rm cal,GC})$. Full nonlinear logarithmic terms and exact anchor and supernova redshifts are retained in all likelihood evaluations.

\subsection{Local Degeneracy Directions}\label{sec:geometry}
Expanding eqs.~(\ref{eq:crsmean}) and (\ref{eq:gcmean}) to first order around $\eta_0 = 0$ for closely matched pair redshifts ($z_{\rm SN} \approx z_{\rm anchor}$) and a common linear redshift basis reveals why the two probes are complementary under $\mathcal H_{\rm C}$. Under $\mathcal H_{\rm C}$ ($\eta_X = \eta_{\rm opt} = 1+\eta_0 z$), the effective linear redshift slopes constrained by the CRS and GC residuals are
\begin{equation}
q_{\rm CRS}\simeq\epsilon_1+K\eta_0,\qquad
q_{\rm GC}\simeq\epsilon_1-K\eta_0.\label{eq:directions}
\end{equation}
Thus, in the $(\epsilon_1, \eta_0)$ plane, the CRS degeneracy ridge has local slope $\mathrm{d}\epsilon_1/\mathrm{d}\eta_0 \simeq -K \approx -2.17$, whereas the GC degeneracy ridge has the opposite slope $\mathrm{d}\epsilon_1/\mathrm{d}\eta_0 \simeq +K \approx +2.17$. Combining the two probes intersects these opposing ridges and breaks the first-order collinearity between $\epsilon_1$ and $\eta_0$.

Under $\mathcal H_{\rm O}$ ($\eta_X = 1$), by contrast, the $-2K\ln\eta_X$ term vanishes from eq.~(\ref{eq:gcmean}). For a shared redshift basis, the two columns of the local response matrix are proportional at the duality null ($q_{\rm CRS} = q_{\rm GC} \simeq \epsilon_1 + K\eta_0$), leaving only weak higher-order logarithmic curvature (or shape differences when distinct redshift bases are adopted) to distinguish the two parameters. In the cluster baseline of Hu et al.~\cite{Hu2026Cluster}, the reported cluster distances from Bonamente et al.~\cite{Bonamente2006} were inserted directly into the optical distance-duality relation $D_L = \eta(z) D_A (1+z)^2$ without the $\eta_X^2$ SZ/X-ray scaling factor; in our expanded notation, that mean model corresponds mathematically to $\mathcal H_{\rm O}$. Comparing $\mathcal H_{\rm C}$ and $\mathcal H_{\rm O}$ on the identical 87-pair dataset therefore directly isolates the effect of changing the SZ/X-ray response at a fixed sample size and assignment.

\subsection{Likelihood, Priors, and Convergence}\label{sec:inference}
Conditioned on the latent cluster offsets $\bm{\delta\mu}$, the log-likelihood for the 87-dimensional residual vector $\bm{r}$ is multivariate Gaussian:
\begin{equation}
\ln\mathcal L=-\frac{1}{2}\left[\bm{r}^T\mathbf{C}^{-1}\bm{r}+
\ln\det \mathbf{C}+N\ln(2\pi)\right],
\end{equation}
where $\mathbf{C}$ combines the $87\times 87$ extracted \pantheon\ covariance matrix $\mathbf{P}\mathbf{C}_{\rm SN}\mathbf{P}^T$ with the diagonal radio angular-size variances, the additional $19.026\%$ cluster random variance, and the probe-specific empirical scatter variances $s_{\rm CRS}^2$ and $s_{\rm GC}^2$. The common ruler scale $l_m$ and cluster calibration offset $\delta_{\rm cal,GC}$ enter through the mean vector rather than as diagonal noise.

Table~\ref{tab:priors} lists all seven global parameters, their prior distributions, and the baseline common-response ($\mathcal H_{\rm C}$) posterior constraints. To ensure $\eta(z) = 1+\eta_0 z > 0$ at all supernova and anchor redshifts used by the model, we take $z_{\max}=\max(z_{\rm SN},z_{\rm anchor})=2.26137$ (the largest anchor redshift is $2.198$). All baseline fits share $\eta_0>-1/z_{\max}+10^{-8}=-0.4422098009$, where the small numerical margin enforces strict positivity, together with $\eta_0<2$; in section~\ref{sec:robustness} we test expanded prior domains with $|\epsilon_1|<10$ and $\eta_0<8$. Exact physical-prior Jacobians are retained when transforming between $(l_m, \delta_{\rm cal,GC})$ and $(u_R, g_C)$.

\begin{table}[tbp]
\footnotesize
\caption{Global model parameters, prior distributions, and baseline joint posterior constraints (37GC+50CRS under $\mathcal H_{\rm C}$). Quoted intervals are central 16--84\% quantiles}\label{tab:priors}
\begin{tabular*}{\textwidth}{@{\extracolsep{\fill}}lll}
\toprule
Parameter & Prior distribution & Joint posterior ($\mathcal H_{\rm C}$)\\\midrule
$M_B^0$ (mag) & Uniform $(-21,-18)$ & $-19.240_{-0.188}^{+0.187}$\\
$\epsilon_1$ (mag) & Uniform $(-5,5)$ & $-0.180_{-0.267}^{+0.279}$\\
$\eta_0$ & Uniform $(-0.442210,2)$; $\eta(z)>0$ & $0.094_{-0.114}^{+0.124}$\\
$l_m$ (pc) & $\mathcal N(11.03,0.25^2)$, $5<l_m<20$ & $11.033_{-0.249}^{+0.245}$\\
$s_{\rm CRS}$ (mag) & Half-normal $(0, 0.5^2)$; $0<s_{\rm CRS}<2$ & $0.442_{-0.077}^{+0.087}$\\
$s_{\rm GC}$ (mag) & Half-normal $(0, 0.5^2)$; $0<s_{\rm GC}<2$ & $0.147_{-0.102}^{+0.142}$\\
$\delta_{\rm cal,GC}$ & $\mathcal N(0,0.12052^2)$; $\delta_{\rm cal,GC}>-1$ & $-0.005_{-0.093}^{+0.100}$\\
\bottomrule
\end{tabular*}
\tablecomments{Empirical residual scatter priors are half-normal distributions with scale $0.5$~mag truncated at $2$~mag. Because $s_{\rm GC}$ is restricted to be non-negative, its one-sided 95\% upper limit is $s_{\rm GC} < 0.388$~mag, consistent with zero excess cluster dispersion beyond the Bonamente et al.~\cite{Bonamente2006} error budget.}
\end{table}

For the baseline endpoint and uncertainty-control analyses, we sample each configuration with two independent Markov chains until the rank-normalized split-chain diagnostic satisfies $\widehat{R} < 1.01$ and both bulk and tail effective sample sizes exceed $400$. Proposal-scale adaptation is restricted strictly to the discarded burn-in phase, and independent \texttt{emcee} ensemble runs~\cite{ForemanMackey2013} are used for the piecewise asymmetric-error controls. For the continuous-response scan, independent X-ray response, exponential duality, redshift-law matrix, and stress tests in sections~\ref{sec:scan}--\ref{sec:forms}, we evaluate the identical hierarchical posterior via randomized quasi-Monte Carlo importance integration, cross-checked directly against the archived endpoint chains (appendix~\ref{app:matrix}).

\section{Joint Constraints and Degeneracy}\label{sec:results}

\subsection{Individual Probes versus Joint Inference}
\begin{figure}[tbp]\centering
\includegraphics[width=.72\textwidth]{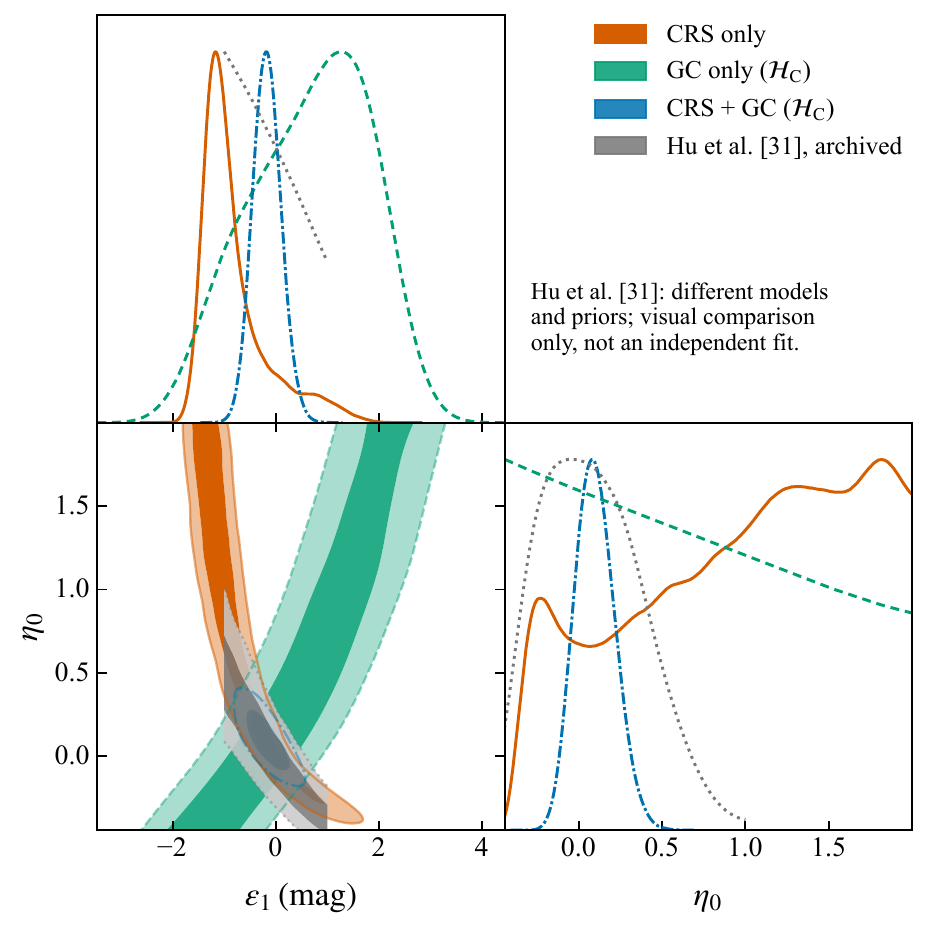}
\caption{Marginalized posterior contours (68\% and 95.45\%) in the $(\epsilon_1, \eta_0)$ plane for the 50CRS subset, the 37GC subset under $\mathcal H_{\rm C}$, and the joint 37GC+50CRS fit under $\mathcal H_{\rm C}$, overlaid with an archived-code reproduction of the 38-cluster analysis of Hu et al.~\cite{Hu2026Cluster} for visual reference. Because Hu et al.~\cite{Hu2026Cluster} shares \pantheon\ supernovae and cluster data with our sample and uses an $\mathcal H_{\rm O}$-type mean model with $\epsilon,\eta\in[-1,1]$, it is shown strictly for comparison and is never multiplied with our likelihood. Positive residuals select the lower cluster distance error in this reproduction; implementation--text differences are documented in appendix~\ref{app:earlier}.}\label{fig:groups}
\end{figure}

Table~\ref{tab:groups} and Figure~\ref{fig:groups} compare the single-probe subsets and the combined 87-pair sample. Consistent with the local analytical derivatives in eq.~(\ref{eq:directions}), the 50CRS subset alone exhibits a strong negative correlation between luminosity evolution and distance duality ($\rho_{\epsilon\eta} = -0.856$, with $\epsilon_1 = -1.010_{-0.336}^{+0.753}$~mag and $\eta_0 = 1.043_{-0.898}^{+0.666}$ shaped by projection along the curved prior volume), whereas the 37GC subset under the common response $\mathcal H_{\rm C}$ exhibits a strong positive correlation ($\rho_{\epsilon\eta} = +0.861$, with $\epsilon_1 = 0.794_{-1.418}^{+1.105}$~mag and $\eta_0 = 0.629_{-0.753}^{+0.889}$).

Combining both probes in our unified 37GC+50CRS likelihood under $\mathcal H_{\rm C}$ intersects these two opposing degeneracy ridges, yielding
\begin{equation}
\epsilon_1 = -0.180_{-0.267}^{+0.279}\ \mathrm{mag},\qquad
\eta_0 = 0.094_{-0.114}^{+0.124},
\end{equation}
with zero lying within each parameter's marginal central 68\% credible interval and a residual anti-correlation of $\rho_{\epsilon\eta} = -0.754$. Relative to the 50CRS single-probe fit under identical priors, the marginal posterior standard deviation of $\epsilon_1$ decreases from $0.657$ to $0.276$~mag (a factor of $2.38$), and that of $\eta_0$ decreases from $0.674$ to $0.119$ (a factor of $5.65$). Because the single-probe marginals are bounded by the adopted prior box, these contraction ratios depend on both the prior support and the assumed cluster response; under $\mathcal H_{\rm O}$, the corresponding CRS-to-joint standard-deviation ratios are $0.94$ and $1.11$.

\begin{table}[tbp]
\footnotesize
\caption{Comparison of single-probe subsets, sample compositions, and cluster response hypotheses. Quoted intervals are central 16--84\% posterior quantiles marginalized over all calibration and dispersion parameters}\label{tab:groups}
\begin{tabular*}{\textwidth}{@{\extracolsep{\fill}}llccc}
\toprule
Dataset & Cluster response & $\epsilon_1$ (mag) & $\eta_0$ & $\rho_{\epsilon\eta}$\\\midrule
50CRS only & --- & $-1.010_{-0.336}^{+0.753}$ & $1.043_{-0.898}^{+0.666}$ & $-0.856$\\
37GC only & $\mathcal H_{\rm C}$ ($\eta_X=\eta_{\rm opt}$) & $0.794_{-1.418}^{+1.105}$ & $0.629_{-0.753}^{+0.889}$ & $+0.861$\\
37GC only & $\mathcal H_{\rm O}$ ($\eta_X=1$) & $-1.532_{-0.981}^{+1.409}$ & $0.828_{-0.863}^{+0.800}$ & $-0.851$\\
37GC+50CRS (primary) & $\mathcal H_{\rm C}$ ($\eta_X=\eta_{\rm opt}$) & $-0.180_{-0.267}^{+0.279}$ & $0.094_{-0.114}^{+0.124}$ & $-0.754$\\
38GC+49CRS (complete-GC) & $\mathcal H_{\rm C}$ ($\eta_X=\eta_{\rm opt}$) & $-0.086_{-0.266}^{+0.281}$ & $0.053_{-0.107}^{+0.116}$ & $-0.750$\\
37GC+50CRS (optical-only control) & $\mathcal H_{\rm O}$ ($\eta_X=1$) & $-0.811_{-0.478}^{+0.927}$ & $0.609_{-0.657}^{+0.705}$ & $-0.894$\\
\bottomrule
\end{tabular*}
\tablecomments{The two 37GC rows and the two 37GC+50CRS rows use the exact same matched observations, covariance matrices, and priors, changing only the cluster duality response ($\mathcal H_{\rm C}$ vs.\ $\mathcal H_{\rm O}$). The 38GC+49CRS row enforces cluster completeness within the 87-pair global assignment.}
\end{table}

\subsection{Dependence on the Cluster X-Ray Response}\label{sec:optical}
To test whether the contraction of the joint posterior under $\mathcal H_{\rm C}$ is driven by the distinct SZ/X-ray duality response rather than merely by increasing the total sample size from 50 to 87 pairs, we repeat the fit under $\mathcal H_{\rm O}$ ($\eta_X = 1$) while holding all 87 matched pairs, supernova covariances, cluster measurement errors, and priors strictly identical.

\begin{figure}[tbp]\centering
\includegraphics[width=.92\textwidth]{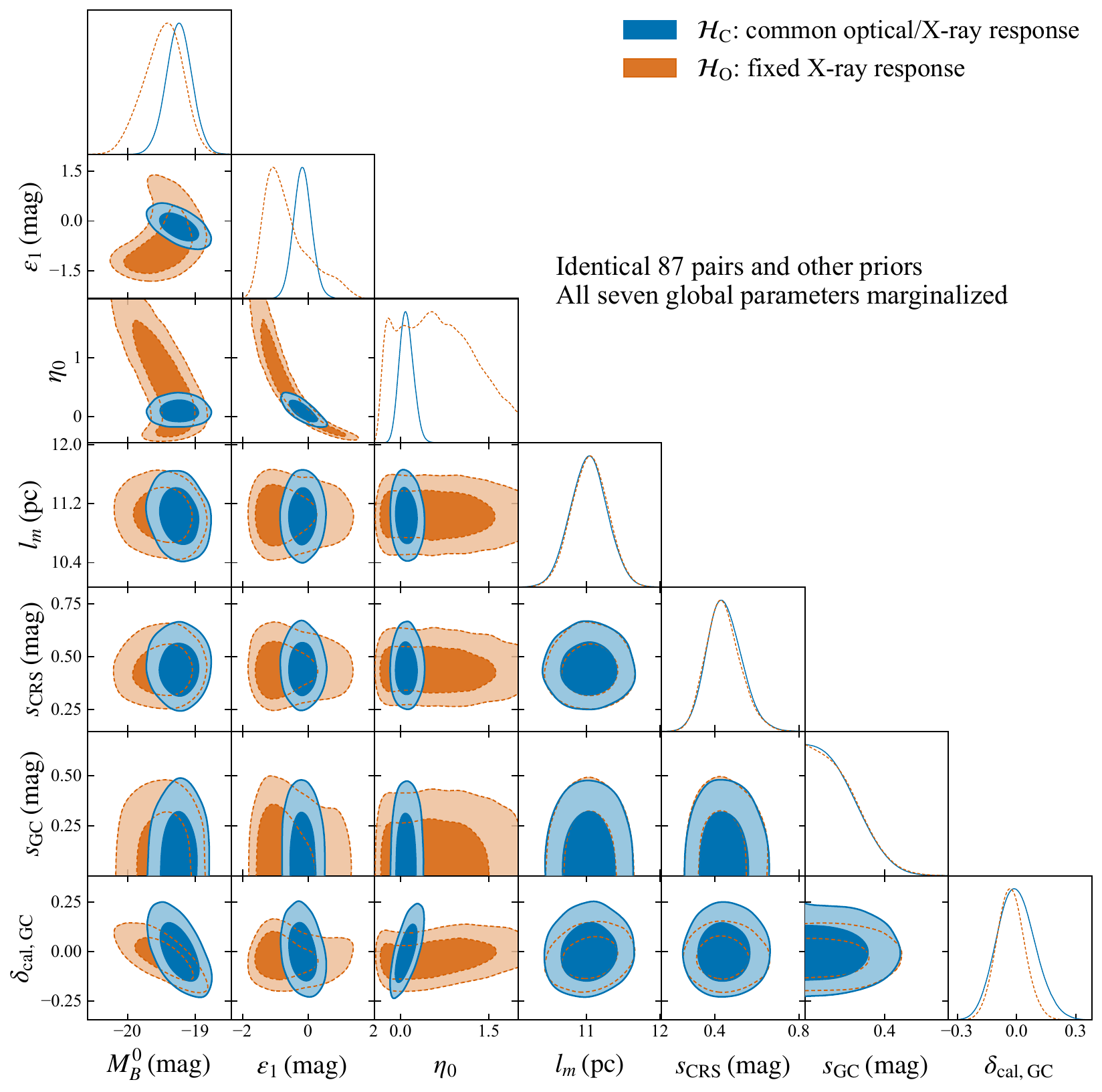}
\caption{Seven-parameter posterior comparison on the identical 87-pair dataset (37GC+50CRS) between the common optical/X-ray response ($\mathcal H_{\rm C}$, blue) and the fixed X-ray response ($\mathcal H_{\rm O}$, orange). Contours enclose 68\% and 95.45\% posterior mass.}\label{fig:responses}
\end{figure}

As shown in Table~\ref{tab:groups} and Figure~\ref{fig:responses}, switching from $\mathcal H_{\rm C}$ to $\mathcal H_{\rm O}$ reverses the 37GC single-probe correlation from $+0.861$ to $-0.851$, aligning it with the negative degeneracy direction of the radio sample. Consequently, the joint 37GC+50CRS fit under $\mathcal H_{\rm O}$ remains strongly degenerate, yielding $\epsilon_1 = -0.811_{-0.478}^{+0.927}$~mag and $\eta_0 = 0.609_{-0.657}^{+0.705}$ with $\rho_{\epsilon\eta} = -0.894$ (marginal standard deviations of $0.703$~mag and $0.605$). Changing the cluster propagation assumption alone shifts the joint posterior median of $\epsilon_1$ by $0.631$~mag ($2.28$ times the $\mathcal H_{\rm C}$ marginal standard deviation), demonstrating that for a shared redshift basis, a specified nonzero SZ/X-ray response is required to remove first-order collinearity on the identical dataset, with opposite first-order response signs under $\mathcal H_{\rm C}$ providing strong leverage.

\subsection{Continuous Response, Independent X-Ray Duality, and Area Projection}\label{sec:scan}
To examine how identifiability degrades between $\mathcal H_{\rm C}$ and $\mathcal H_{\rm O}$ while preserving $\eta_X(0)=\eta_{\rm opt}(0)=1$, we first parameterize the effective cluster response as
\begin{equation}
\eta_X(z)=\eta_{\rm opt}(z)^a,\qquad 0\leq a\leq 1,
\label{eq:interpolation}\end{equation}
so that $D_A^{\rm SZ/X}(z) = \eta_{\rm opt}(z)^{2a} D_A(z)$ while holding the standard SZ, CMB, and intracluster-plasma relations fixed, recovering $\mathcal H_{\rm O}$ at $a=0$ and $\mathcal H_{\rm C}$ at $a=1$ with $\eta_X/\eta_{\rm opt}=\eta_{\rm opt}^{a-1}$. Phenomenologically, $2a$ represents the net effective power-law exponent relating $D_A^{\rm SZ/X}$ to $\eta_{\rm opt}$ in restricted scenarios whose net effect reduces to a single power law in $\eta_{\rm opt}(z)$~\cite{Holanda2012}; we do not separately fit modified CMB temperature--redshift or plasma parameters. For closely matched pair redshifts and small $\eta_0$, the first-order cluster slope becomes $q_{\rm GC} \simeq \epsilon_1 + (1-2a)K\eta_0$, and the Jacobian determinant of $(q_{\rm CRS}, q_{\rm GC})$ with respect to $(\epsilon_1, \eta_0)$ is $-2aK$. Notably, at $a = 0.5$ the leading $\eta_0$ dependence cancels in the cluster residual ($q_{\rm GC} \simeq \epsilon_1$) while remaining active in the radio residual ($q_{\rm CRS} \simeq \epsilon_1 + K\eta_0$), still providing local separation even before the two slopes acquire opposite signs. When $a$ is treated as an unknown parameter, however, the inter-probe slope difference constrains only the product $2aK\eta_0$ (yielding $a\eta_0 = 0.106$, 95\% $[-0.063, 0.402]$, and an illustrative $z=0.6$ cluster propagation contrast $2Ka\ln(1+0.6\eta_0) = 0.236$~mag, 95\% $[-0.174, 0.800]$~mag), and at exact duality ($\eta_0 = 0$) every value of $a$ yields the identical forward prediction.

\begin{figure}[tbp]\centering
\includegraphics[width=.96\textwidth]{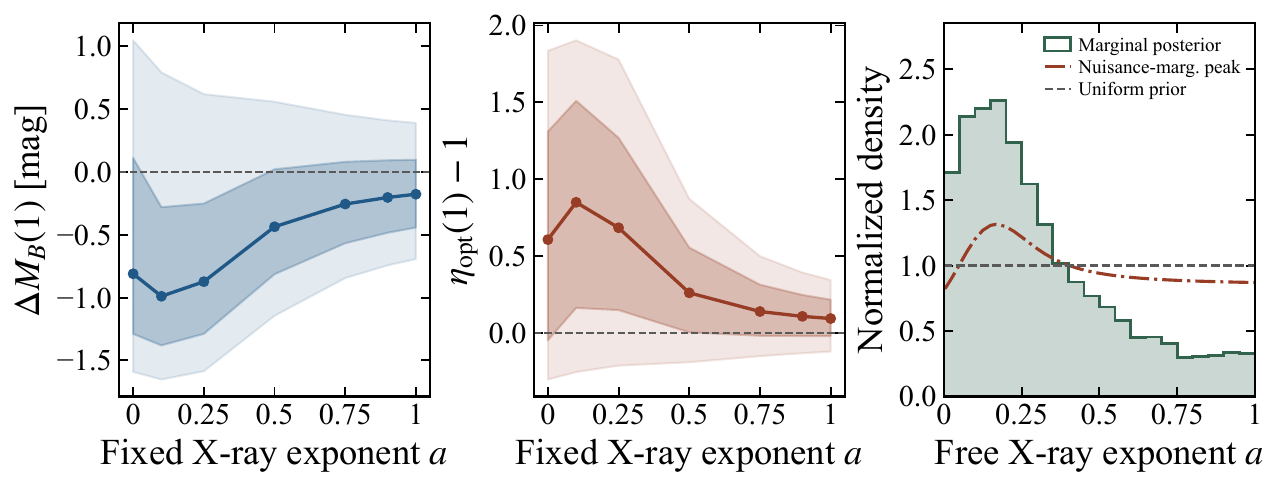}
\caption{Dependence of joint constraints on the effective cluster X-ray response exponent $a$ in $\eta_X(z)=\eta_{\rm opt}(z)^a$ for the identical 87 pairs under linear redshift laws. Left and middle: conditional medians (circles) and central 68\% and 95\% credible bands for $\Delta M_B(1)=\epsilon_1$ and $\eta_{\rm opt}(1)-1=\eta_0$ at seven fixed values of $a$. Right: marginalized posterior density of $a$ under a uniform prior (shaded histogram) compared in shape with the unit-area-normalized peak of the nuisance-marginalized likelihood $L_{\rm marg}^{\max}(a)$ across a 43-point scan (dash-dotted curve) and the uniform prior (dashed line), illustrating that under the baseline priors the low-$a$ posterior peak is dominated by degeneracy-area expansion.}\label{fig:scan}
\end{figure}

Figure~\ref{fig:scan} presents conditional posteriors at $a \in \{0, 0.10, 0.25, 0.50, 0.75, 0.90, 1\}$ alongside a joint fit with a uniform prior $a \sim \mathcal U(0,1)$. As $a$ increases from $0$, the conditional median of $\epsilon_1$ initially dips from $-0.81$~mag at $a=0$ to $-0.99$~mag at $a=0.10$---where a small cluster response partially relaxes nonlinear logarithmic curvature along the $\eta_0 > 0$ ridge---before contracting smoothly through $-0.44_{-0.38}^{+0.46}$~mag at $a=0.50$ to $-0.18_{-0.26}^{+0.27}$~mag at $a=1$. When $a$ is marginalized over $\mathcal U(0,1)$, the posterior median of $a$ is $0.24$ (central 95\% interval $[0.02, 0.91]$), and the marginalized science posteriors broaden to $\epsilon_1 = -0.70$~mag (68\% interval $[-1.23, -0.07]$, 95\% interval $[-1.58, 0.66]$) and $\eta_0 = 0.47$ (68\% $[0.04, 1.20]$, 95\% $[-0.22, 1.80]$) with $\rho_{\epsilon\eta} = -0.89$.

Under the baseline priors, the concentration of the marginal $a$ posterior toward $a \lesssim 0.3$ is dominated by two-dimensional area expansion rather than a strong likelihood preference against $\mathcal H_{\rm C}$. Evaluating the 42-dimensional nuisance-marginalized likelihood $L_{\rm marg}(\epsilon_1, \eta_0 \mid a)$ conditioned on the baseline nuisance priors (right panel of Figure~\ref{fig:scan} and appendix~\ref{app:matrix}) shows that across a 43-point dense scan of $a \in [0, 1]$, the peak value $2\Delta\ln L_{\rm marg}^{\max}$ varies by $\approx 0.93$ (from $0.45$ near $a=0.005$ to $\approx 1.38$ near $a=0.168$, compared with $0.56$ at $a=1$ and $0.48$ at $a=0$ relative to the exact null). For the baseline priors, the marginal density at $a=0.10$ is $8.07$ times its value at $a=1$: the nuisance-marginalized peak changes by a factor of $1.38$, whereas the effective area $V_{\rm eff}(a) = \iint L_{\rm marg}(\epsilon_1, \eta_0 \mid a)\,\mathrm{d}\epsilon_1 \mathrm{d}\eta_0 / L_{\rm marg}^{\max}(a)$ in the $(\epsilon_1, \eta_0)$ plane expands by a factor of $5.85$, from $0.132$ to $0.772$~mag (at $a=0$, the corresponding ratios relative to $a=1$ are $5.54 = 0.96 \times 5.75$). The reopened degeneracy area therefore contributes most of the difference. Because positivity truncates $\eta_0$ at $-0.442$ while leaving $\eta_0 < 2$ open, this expanded degeneracy tube lies predominantly at $\eta_0 > 0$ and $\epsilon_1 < 0$. Narrowing $(\epsilon_1, \eta_0)$ to $|\epsilon_1| \le 0.5$~mag, $|\eta_0| \le 0.25$---which simultaneously restricts the allowed data trends---shifts the $a$ median to $0.47$ (95\% $[0.02, 0.97]$). Conversely, reweighting the baseline fit with $\mathrm{Beta}(1,2)$ or $\mathrm{Beta}(2,1)$ priors on $a$ shifts the $\epsilon_1$ median to $-0.81$ or $-0.46$~mag, widening the box to $|\epsilon_1|<10, \eta_0<8$ gives $-0.75$~mag, and interpolating linearly in the factor via $\eta_X(z)=1+a[\eta_{\rm opt}(z)-1]$ yields $-0.65$~mag (68\% $[-1.21, -0.04]$).

Because eq.~(\ref{eq:interpolation}) still binds $\eta_X$ to have the same sign of deviation ($\eta - 1$) and zero point as $\eta_{\rm opt}$, we perform a stronger test that decouples the optical and X-ray bands completely:
\begin{equation}
\eta_{\rm opt}(z)=1+D z,\qquad \eta_X(z)=1+D_X z,
\label{eq:indepx}\end{equation}
assigning $D$ and $D_X$ independent uniform priors over $(-0.442210, 2)$. At leading order near zero, the two probes constrain
\begin{equation}
q_{\rm CRS}\simeq\epsilon_1+K D,\qquad
q_{\rm GC}\simeq\epsilon_1+K D-2K D_X,
\end{equation}
so their slope difference directly measures $q_{\rm CRS} - q_{\rm GC} \simeq 2K D_X$ while leaving $\epsilon_1$ and $D$ degenerate. Evaluating this 45-dimensional model on the identical 87 pairs (appendix~\ref{app:matrix}, Table~\ref{tab:extdiag}) yields a well-localized X-ray slope $D_X = 0.125$ (68\% $[0.012, 0.244]$, 95\% $[-0.092, 0.366]$, $\sigma = 0.117$), whereas the optical duality and evolution posteriors reopen to $\epsilon_1 = -0.97$~mag (68\% $[-1.38, -0.09]$~mag, 95\% $[-1.65, 1.03]$~mag, $\sigma = 0.70$~mag) and $D = 0.82$ (95\% $[-0.30, 1.91]$, $\sigma = 0.64$) with $\rho_{\epsilon D} = -0.893$. Relaxing the $D_X$ lower bound to require positivity only across the 37 clusters ($D_X > -1/0.826 + 10^{-8}$) yields virtually identical constraints ($D_X = 0.125$, 95\% $[-0.091, 0.366]$; $\epsilon_1 = -0.98$~mag). For the shared linear redshift basis and stable ruler scales, the inter-probe slope contrast constrains the effective X-ray cluster response $D_X$; when the two band responses vary independently, these 87 pairs leave luminosity evolution and optical duality strongly correlated.

\subsection{Sample Composition and Conditional Exact-CDDR Benchmark}\label{sec:conditional}
Evaluating the complete-cluster 38GC+49CRS sample under $\mathcal H_{\rm C}$ yields $\epsilon_1 = -0.086_{-0.266}^{+0.281}$~mag and $\eta_0 = 0.053_{-0.107}^{+0.116}$ ($\rho_{\epsilon\eta} = -0.750$; independent quasi-Monte Carlo integration gives $-0.091$~mag and $0.052$). Relative to the primary 37GC+50CRS optimum, reassigning the single supernova \texttt{Manipogo} from \texttt{P~1252+11} to \texttt{CL J1226.9+3332} shifts the $\epsilon_1$ posterior median by $+0.094$~mag, or $0.34$ of the baseline marginal posterior standard deviation.

To connect directly with single-channel tests of \snia\ luminosity evolution that assume exact distance duality ($\eta_0 \equiv 0$), we also evaluate the 50 matched CRS from our unified assignment with $\eta_0 = 0$ held fixed while marginalizing over $M_B^0$, $l_m$, and the empirical radio scatter $s_{\rm CRS}$. Over anchor redshifts $0.462 \le z_{\rm anchor} \le 2.198$ (paired supernovae $0.462 \le z_{\rm SN} \le 2.261$), this 50-pair conditional radio benchmark yields
\begin{equation}
\epsilon_1 = -0.025_{-0.207}^{+0.208}\ \mathrm{mag}\quad (\eta_0 \equiv 0,\ \mathrm{50CRS}),
\end{equation}
showing no evidence for secular luminosity drift at high redshift when exact distance duality is imposed as a prior.

\section{Sensitivity and Recovery Checks}\label{sec:robustness}

\subsection{Prior-Domain Sensitivity}
In single-probe joint fits (or under $\mathcal H_{\rm O}$), the extended, curved degeneracy ridge makes one-dimensional marginal summaries sensitive to the width of the uniform prior box. To verify that our primary common-response ($\mathcal H_{\rm C}$) constraints are locally identified by the likelihood rather than truncated by the baseline prior boundaries ($|\epsilon_1|<5$, $\eta_0<2$), we widen the prior domain to $|\epsilon_1|<10$ and $\eta_0<8$ while keeping positivity $\eta(z)>0$ and all other priors unchanged.

\begin{figure}[tbp]\centering
\includegraphics[width=.70\textwidth]{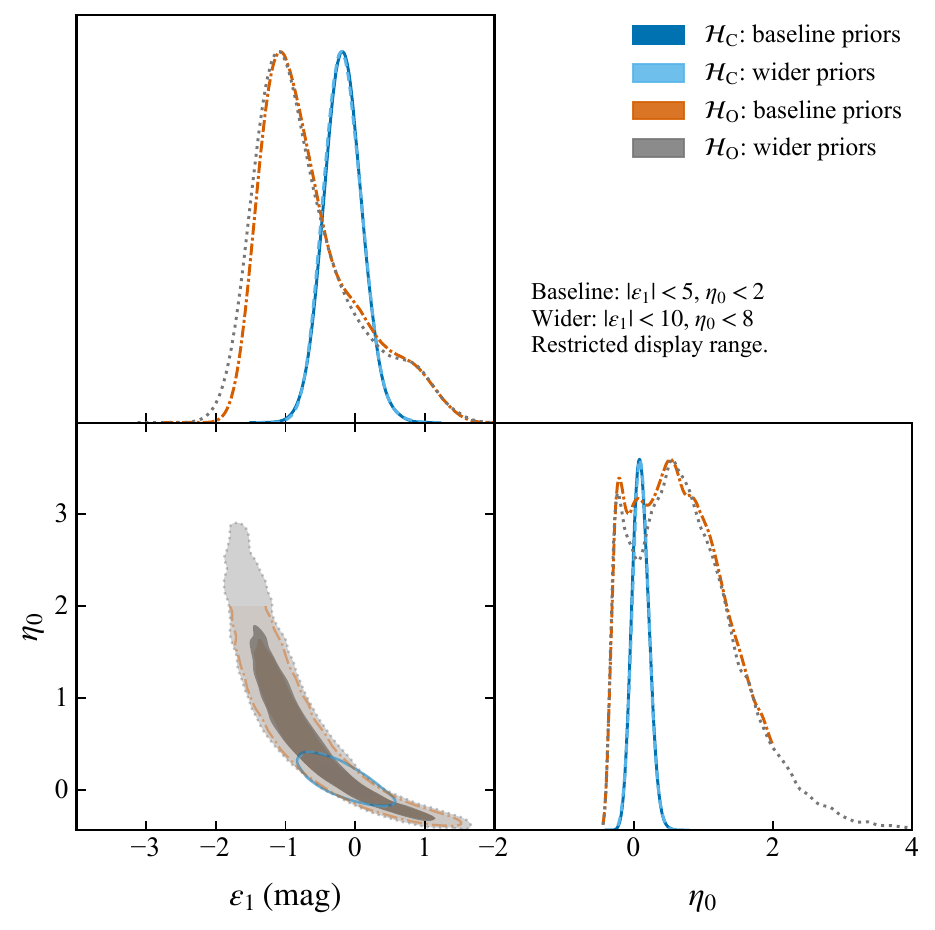}
\caption{Prior-domain sensitivity; prior bounds are listed in the figure. The two-dimensional ranges are $-4\leq\epsilon_1\leq2$ and $-0.44221\leq\eta_0\leq4$; the right-hand $\eta_0$ marginal starts at $-2$. Chains and fitted priors are unchanged; outlying tails are not shown. The $\mathcal H_{\rm C}$ contours overlap, whereas $\mathcal H_{\rm O}$ remains broad. In the wider $\mathcal H_{\rm O}$ chain, $7.27\%$ of retained draws have $\eta_0>2$.}\label{fig:priors}
\end{figure}

Under $\mathcal H_{\rm C}$, the widened prior domain yields $\epsilon_1 = -0.182_{-0.264}^{+0.280}$~mag and $\eta_0 = 0.094_{-0.112}^{+0.123}$, virtually indistinguishable from the baseline result ($\epsilon_1 = -0.180_{-0.267}^{+0.279}$~mag, $\eta_0 = 0.094_{-0.114}^{+0.124}$; Figure~\ref{fig:priors}). Under $\mathcal H_{\rm O}$, by contrast, widening the prior domain shifts the posterior to $\epsilon_1 = -0.872_{-0.512}^{+0.915}$~mag and $\eta_0 = 0.679_{-0.696}^{+0.840}$, confirming that the common-response likelihood localizes $(\epsilon_1, \eta_0)$ well inside the prior boundaries whereas the optical-only model remains prior-boundary sensitive.

\subsection{Calibration Priors, Radio Error Propagation, and Cluster Random Budget}\label{sec:cal_radio}
\begin{figure}[tbp]\centering
\includegraphics[width=.92\textwidth]{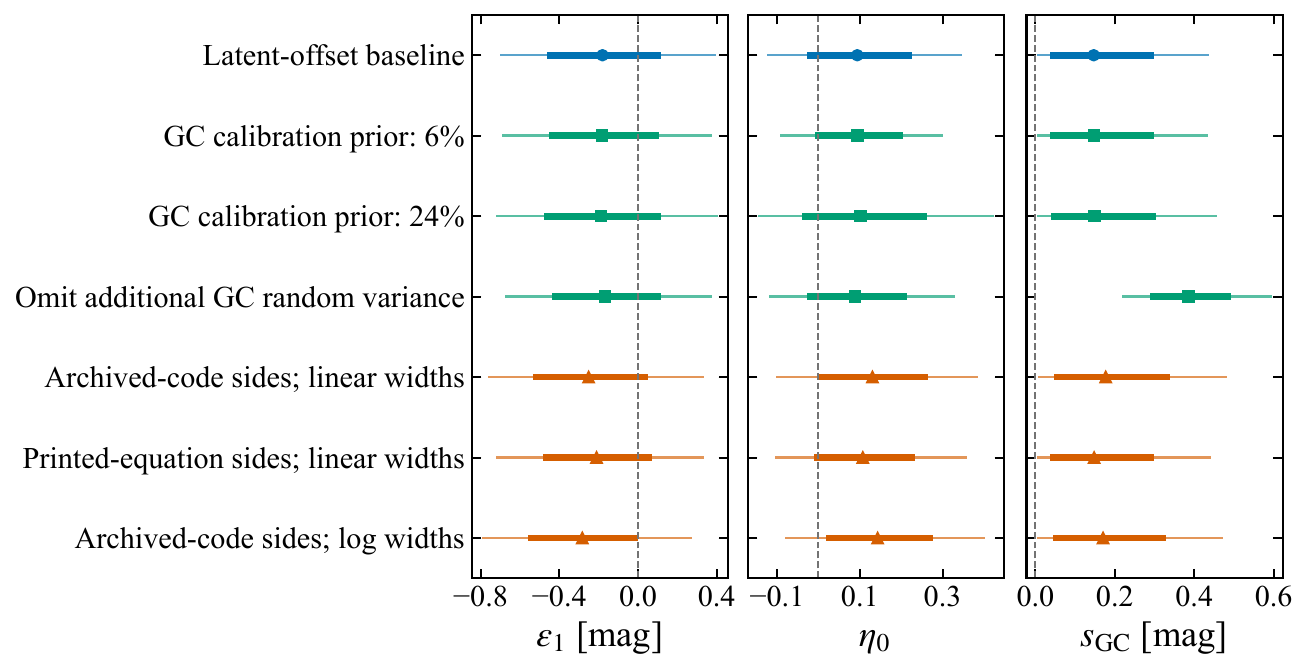}
\caption{Posterior medians, central 68\% intervals (thick bars), and central 95\% intervals (thin bars) for $\epsilon_1$, $\eta_0$, and $s_{\rm GC}$ across the baseline common-response fit and the one-at-a-time sensitivity controls in Table~\ref{tab:sensitivity}.}\label{fig:sensitivity}
\end{figure}

Table~\ref{tab:sensitivity} and Figure~\ref{fig:sensitivity} summarize our baseline one-at-a-time uncertainty-model controls on the 37GC+50CRS sample under $\mathcal H_{\rm C}$, while Table~\ref{tab:extdiag} (appendix~\ref{app:matrix}) tabulates additional radio-calibration and angular-error stress tests. Halving the common cluster calibration prior width from $12.052\%$ to $6\%$ or doubling it to $24\%$ shifts the posterior median of $\epsilon_1$ by less than $0.007$~mag ($\epsilon_1 = -0.182_{-0.256}^{+0.272}$~mag and $-0.187_{-0.274}^{+0.288}$~mag, respectively), while the marginal uncertainty on $\eta_0$ responds as expected to the common cluster distance scale ($\pm 0.098$ for $6\%$ vs.\ $\pm 0.143$ for $24\%$).

Omitting the additional $19.026\%$ random cluster error budget from Table~3 of Bonamente et al.~\cite{Bonamente2006} leaves the science parameters stable ($\epsilon_1 = -0.167_{-0.254}^{+0.266}$~mag, $\eta_0 = 0.088_{-0.106}^{+0.117}$) because the hierarchical empirical cluster dispersion $s_{\rm GC}$ increases from $0.147_{-0.102}^{+0.142}$~mag to $0.386_{-0.088}^{+0.100}$~mag, absorbing the unmodeled cluster-to-cluster variance. Because both terms enter the cluster covariance diagonal as additive variances, fitting $f_{\rm rand}$ and $s_{\rm GC}$ simultaneously would identify only their quadrature sum $(K f_{\rm rand})^2 + s_{\rm GC}^2$, whose combined rms is $0.44$~mag at the baseline scatter median; the $s_{\rm GC}$ posterior and upper limit in Table~\ref{tab:priors} are therefore conditional on the adopted $19.026\%$ floor.

Because the Cao et al.~\cite{Cao2017} linear-size calibration ($l_m = 11.03 \pm 0.25$~pc) was derived from the same parent VLBI catalog using cosmic chronometers, that prior cannot be treated as strictly statistically independent of our 50 matched CRS. Widening its Gaussian prior fourfold to $\sigma_{l_m} = 1.0$~pc under $\mathcal H_{\rm C}$ yields $\epsilon_1 = -0.178$~mag ($\sigma = 0.279$~mag, $\sigma_{\eta_0} = 0.127$), and replacing it entirely with a flat uniform prior $l_m \sim \mathcal U(5, 20)$~pc gives $\epsilon_1 = -0.165$~mag ($\sigma = 0.292$~mag) while widening $\sigma_{\eta_0}$ from $0.119$ to $0.162$ ($\rho_{\epsilon\eta} = -0.716$). Thus the evolution constraint is insensitive to the ruler calibration, whereas duality precision partially depends on it.

To test the breakdown of linear angular-size error propagation for high-uncertainty CRS (\texttt{GC~0237+04} at $75\%$ and \texttt{P~1327-311} at $197\%$), we replace the fractional variance $(d\theta/\theta)^2$ with a positive lognormal proxy having median $\theta$ and $1\sigma$ half-width $d\theta$ ($\sigma_{\ln\theta} = \operatorname{asinh}(d\theta/\theta)$). Under $\mathcal H_{\rm C}$ this yields $\epsilon_1 = -0.180$~mag ($\sigma = 0.277$~mag), indistinguishable from the baseline; omitting those two sources without rematching likewise leaves $\epsilon_1 = -0.180$~mag unchanged (since large errors are already heavily downweighted), omitting all five CRS with $d\theta/\theta > 20\%$ shifts $\epsilon_1$ to $-0.148$~mag ($\sigma = 0.269$~mag), and omitting the fixed $10\%$ radio error floor while retaining free $s_{\rm CRS}$ gives $\epsilon_1 = -0.178$~mag (Table~\ref{tab:extdiag}). We retain all 87 pairs in our primary results rather than pruning observations a posteriori.

\begin{table}[tbp]
\footnotesize
\setlength{\tabcolsep}{2.5pt}
\caption{Sensitivity controls for the 37GC+50CRS sample under the common-response hypothesis ($\mathcal H_{\rm C}$). The baseline fit is given in Table~\ref{tab:priors}; quoted intervals are central 16--84\% quantiles.}\label{tab:sensitivity}
\begin{tabular*}{\textwidth}{@{\extracolsep{\fill}}lccc@{}}
\toprule
Control specification & $\epsilon_1$ (mag) & $\eta_0$ & $s_{\rm GC}$ (mag)\\\midrule
$6\%$ GC calibration prior & $-0.182_{-0.256}^{+0.272}$ & $0.094_{-0.095}^{+0.101}$ & $0.147_{-0.102}^{+0.144}$\\
$24\%$ GC calibration prior & $-0.187_{-0.274}^{+0.288}$ & $0.102_{-0.134}^{+0.152}$ & $0.149_{-0.102}^{+0.146}$\\
Omit additional $19.026\%$ GC random budget & $-0.167_{-0.254}^{+0.266}$ & $0.088_{-0.106}^{+0.117}$ & $0.386_{-0.088}^{+0.100}$\\
Residual-selected covariance (archived-code sides, linear widths) & $-0.251_{-0.264}^{+0.286}$ & $0.131_{-0.121}^{+0.127}$ & $0.177_{-0.121}^{+0.152}$\\
Residual-selected covariance (printed-equation sides, linear widths) & $-0.210_{-0.255}^{+0.265}$ & $0.107_{-0.109}^{+0.119}$ & $0.148_{-0.103}^{+0.142}$\\
Residual-selected covariance (archived-code sides, logarithmic widths) & $-0.283_{-0.257}^{+0.268}$ & $0.143_{-0.117}^{+0.126}$ & $0.170_{-0.116}^{+0.149}$\\
\bottomrule
\end{tabular*}
\tablecomments{All controls retain the seven-parameter framework on the identical 87 matched pairs. The final three rows evaluate piecewise residual-sign-selected cluster variances in the Gaussian covariance diagonal for comparison with historical conventions.}
\end{table}

\subsection{Asymmetric Cluster-Error Prescriptions}\label{sec:asymmetric}
In the archived implementation of Hu et al.~\cite{Hu2026Cluster}, asymmetric cluster distance errors were handled by inserting a residual-sign-dependent variance $\sigma_\mu^2 = (K\sigma_{D,\pm}/D)^2$ directly into the diagonal of the Gaussian covariance matrix, with positive residuals ($m_B^{\rm corr} - \mu_{\rm model} > 0$) selecting the lower distance error $\sigma_{D,-}$ in the archived code and the upper distance error $\sigma_{D,+}$ in the printed eq.~(6) of that paper. For this residual-selected correlated prescription, the usual Gaussian determinant factor has not been shown here to supply the global normalization over data space. Discontinuity alone does not imply a failure of normalization. We therefore retain these historical conventions as sensitivity controls and use the explicitly normalized latent-offset proxy of eq.~(\ref{eq:latent}) for the baseline analysis.

To quantify how much this methodological choice affects the joint inference, we evaluate three piecewise covariance controls on the identical 87-pair dataset (final three rows of Table~\ref{tab:sensitivity} and appendix~\ref{app:asym}): (i)~the archived-code error side with linear propagation $\sigma_\mu = K\sigma_{D,\pm}/D$ ($\epsilon_1 = -0.251_{-0.264}^{+0.286}$~mag); (ii)~the printed-equation error side with linear propagation ($\epsilon_1 = -0.210_{-0.255}^{+0.265}$~mag); and (iii)~the archived-code error side with logarithmic endpoint widths from eq.~(\ref{eq:logwidths}) ($\epsilon_1 = -0.283_{-0.257}^{+0.268}$~mag, whose central 68\% upper endpoint is $-0.015$~mag while its central 95\% interval $[-0.784, 0.266]$~mag comfortably encloses zero).

Across all six sensitivity controls in Table~\ref{tab:sensitivity} and the 38GC+49CRS sample-composition check in Table~\ref{tab:groups}, the posterior median of $\epsilon_1$ ranges from $-0.283$ to $-0.086$~mag around the baseline value of $-0.180$~mag. The maximum displacement of $0.103$~mag corresponds to $0.37$ of the baseline marginal posterior standard deviation ($0.276$~mag), with the asymmetric cluster-error treatment accounting for the largest shift and the calibration-prior and random-budget controls contributing less than $0.02$~mag. Because these controls represent alternative modeling prescriptions rather than independent additive error sources, we report this range of posterior medians alongside the baseline credible interval rather than adding them in quadrature. This $0.103$~mag variation characterizes sensitivity to internal measurement and sample-selection prescriptions at fixed $\mathcal H_{\rm C}$; by contrast, varying the cluster X-ray propagation response shifts the $\epsilon_1$ median by $0.631$~mag between the two endpoints and by up to $0.81$~mag among the reported fixed-$a$ grid points (at $a = 0.10$, section~\ref{sec:scan}).

\subsection{Redshift Laws, Exponential Duality, Overlap, and Scale Drift}\label{sec:forms}
Because the 37 matched clusters ($0.142 \le z_{\rm anchor} \le 0.826$, median $0.291$) and 50 matched radio sources ($0.462 \le z_{\rm anchor} \le 2.198$, median $0.997$) occupy different redshift ranges, cross-probe separation relies partly on the assumed functional forms of $M_B(z)$ and $\eta_{\rm opt}(z)$. We therefore evaluate the full $3\times 3$ matrix of models at both $\mathcal H_{\rm C}$ and $\mathcal H_{\rm O}$ formed by fixing each departure to zero or modeling it linearly in $z$ or logarithmically in $\ln(1+z)$. To compare physical amplitudes at a common reference redshift $z=1$, we write
\[
 M_B(z)=M_B^0+E\,b_M(z),\qquad \eta_{\rm opt}(z)=1+D\,b_\eta(z),
\]
where each active basis is normalized to unity at $z=1$, namely $b(z) = z$ or $b(z) = \ln(1+z)/\ln 2$, so that $E = \Delta M_B(1)$ in magnitudes and $D = \eta_{\rm opt}(1)-1$ (the unnormalized $\ln(1+z)$ slope equals the pivot amplitude divided by $\ln 2$). Imposing the common prior domain $|E|<5$ and $-0.442210<D<2$ enforces strict positivity across all 87 pairs for both basis shapes, although it excludes a small portion of physically admissible negative $D$ values under the logarithmic law. Across all four two-parameter combinations under $\mathcal H_{\rm C}$ (appendix~\ref{app:matrix}, Table~\ref{tab:matrix}), the inferred evolution amplitude at $z=1$ remains tightly clustered, with medians spanning $-0.18$ to $-0.13$~mag and every 68\% interval enclosing zero. Under $\mathcal H_{\rm O}$, by contrast, the four two-parameter medians span $-1.37$ to $-0.45$~mag, with logarithmic evolution paired with linear duality excluding zero at 68\% ($[-1.94, -0.06]$~mag) while enclosing it at 95\%.

To verify directly that separation under $\mathcal H_{\rm C}$ is not an artifact of nonlinear logarithmic curvature in $\ln(1+Dz)$, we also test an exponential duality parameterization,
\begin{equation}
\eta_{\rm opt}(z)=(1+D)^z,
\end{equation}
keeping the identical $z=1$ pivot amplitude $D = \eta_{\rm opt}(1)-1$ and prior bounds. Under $\mathcal H_{\rm O}$, the model mean collapses strictly to the single linear combination $[\epsilon_1 + K\ln(1+D)]z$ at all redshifts, eliminating even higher-order curvature; accordingly, the $\mathcal H_{\rm O}$ uncertainty expands to $\sigma(\epsilon_1) = 1.00$~mag with $\rho_{\epsilon D} = -0.963$ ($\epsilon_1 = -1.25$~mag; free-$a$ gives $\sigma(\epsilon_1)=0.84$~mag, $\rho = -0.959$). Under $\mathcal H_{\rm C}$, however, the constraint remains virtually unchanged at $\epsilon_1 = -0.183$~mag ($\sigma = 0.286$~mag, 68\% $[-0.467, 0.101]$~mag) and $D = 0.088$ ($\sigma = 0.117$, $\rho = -0.775$; Table~\ref{tab:extdiag}), demonstrating that the separation does not rely on curvature in the optical magnitude term.

Direct anchor-redshift overlap between the two samples occurs over $0.462 \le z_{\rm anchor} \le 0.826$, containing 13 clusters and 18 radio sources. Restricting the likelihood to these 31 pairs (with their extracted $31\times 31$ covariance submatrix and baseline priors) yields $E = -0.97$~mag (68\% $[-1.82, 0.12]$~mag) under $\mathcal H_{\rm C}$ and $-1.92$~mag ($[-3.21, -0.45]$~mag) under $\mathcal H_{\rm O}$, with corresponding $D$ intervals of $[-0.08, 0.19]$ and $[-0.03, 1.64]$. Under $\mathcal H_{\rm C}$, restricting to the overlap window increases the marginal standard deviation of $E$ (extrapolated to $z=1$) from $0.28$ to $0.95$~mag, reflecting the combined effect of reduced sample size, shorter redshift span, and extrapolation to $z=1$. As a complementary full-sample test retaining all 87 pairs, we allow the evolution slope to change above the upper edge of the overlap interval ($z_t = 0.826$) by adding a hinged term $b[(z-z_t)_+ - z(1-z_t)]$, where $(x)_+ = \max(x,0)$, which vanishes at $z=0$ and preserves $E = \Delta M_B(1)$ at $z=1$. Under an illustrative Gaussian prior $b \sim \mathcal N(0, 1^2)$~mag per unit redshift, $\mathcal H_{\rm C}$ yields $E = -0.02$~mag (68\% $[-0.36, 0.31]$~mag) and $b = -0.37$ ($[-0.87, 0.14]$), whereas $\mathcal H_{\rm O}$ gives $E = -0.90$~mag ($[-1.61, 0.19]$~mag), showing that a high-redshift slope transition can shift the $\mathcal H_{\rm C}$ pivot median by $\approx 0.16$~mag.

Finally, we test coherent redshift drifts in the ruler scales themselves. A power-law drift in the intrinsic radio-ruler scale, $l_m(z) = l_m(0)(1+z)^n$~\cite{Cao2017}, introduces $K n \ln(1+z_{\rm CRS})$ into eq.~(\ref{eq:crsmean}), sharing the functional form of logarithmic supernova evolution within the radio block. Repeating the joint linear-law fit with exploratory sensitivity priors $n \sim \mathcal N(0, 0.10^2)$ and $\mathcal N(0, 0.50^2)$ leaves the $\mathcal H_{\rm C}$ evolution median near $-0.18$~mag while broadening its standard deviation from $0.28$ to $0.34$~mag under the wider prior ($n = 0.07$, 68\% $[-0.40, 0.49]$; under $\mathcal H_{\rm O}$, $E = -1.01$~mag, 68\% $[-1.59, -0.10]$~mag). Analogously, introducing a coherent cluster scale drift $\gamma z_{\rm GC}$ into eq.~(\ref{eq:gcmean}) with exploratory priors $\gamma \sim \mathcal N(0, 0.25^2)$ and $\mathcal N(0, 0.50^2)$~mag per unit redshift shifts the $\mathcal H_{\rm C}$ evolution median to $-0.188$ and $-0.213$~mag while broadening $\sigma(\epsilon_1)$ to $0.303$ and $0.369$~mag and $\sigma_{\eta_0}$ to $0.136$ and $0.180$ (Table~\ref{tab:extdiag}). When an independent X-ray slope $D_X$ and coherent cluster drift $\gamma z_{\rm GC}$ are varied simultaneously, the leading inter-probe slope contrast constrains $2K D_X - \gamma$; with $\sigma_\gamma = 0.25$ and $0.50$~mag per unit redshift, $\sigma(D_X)$ widens from $0.117$ to $0.133$ and $0.171$ ($D_X = 0.127$, 95\% $[-0.115, 0.403]$, and $D_X = 0.132$, 95\% $[-0.169, 0.500]$; $\rho_{D_X\gamma} = +0.470$ and $+0.724$), while the effective combination $D_X - \gamma/(2K)$ retains a nearly constant width of $0.117$--$0.119$ (Table~\ref{tab:extdiag}). Our quoted no-drift constraint on $D_X$ therefore assumes negligible coherent cluster-scale drift. These Gaussian priors serve strictly as single-axis sensitivity probes rather than external observational calibrations of source or cluster evolution.

\subsection{Posterior Predictive Residual Checks}\label{sec:ppc}
Because naive $\chi^2/\nu$ summaries are ill-defined for a hierarchical model with 37 informative two-piece latent cluster offsets and two fitted dispersion parameters, we evaluate goodness of fit on the observed 87 pairs via posterior predictive replication~\cite{Gelman1996}. From 4096 posterior draws of each model, we generate synthetic 87-pair residual vectors at the observed redshifts by drawing fresh cluster offsets from eq.~(\ref{eq:latent}) and correlated Gaussian noise from $\mathbf{C}$. Letting $\bar{\bm\mu}$ and $\mathbf{V}$ denote the analytical mean and covariance marginalized over the two-piece cluster offsets at each posterior draw, we evaluate the covariance-weighted quadratic discrepancy
\[
 T=(\bm y-\bar{\bm\mu})^T\mathbf V^{-1}(\bm y-\bar{\bm\mu})
\]
on both the observed data ($T_{\rm obs}$) and the replicated datasets ($T_{\rm rep}$). Under $\mathcal H_{\rm C}$, the posterior median of $T_{\rm obs}$ is $91.3$ compared with a central 95\% replicated interval of $[62.6, 115.3]$, yielding a posterior predictive tail probability $P(T_{\rm rep} \ge T_{\rm obs}) = 0.38$. Under $\mathcal H_{\rm O}$, the median $T_{\rm obs}$ is $92.6$ (95\% replicated interval $[64.1, 115.9]$, tail probability $0.36$), while both the free-$a$ fit and the exact-null ($\epsilon_1 = \eta_0 = 0$) fit yield tail probabilities of $0.38$--$0.39$. Thus, none of the tested propagation hypotheses show obvious misfit in overall residual amplitudes, extreme values, or redshift trends; these checks assess model adequacy rather than performing model selection.

Inspecting standardized individual residuals identifies a single prominent outlier in the radio subset: the compact radio source \texttt{GC~0820+56} paired with \texttt{SN~SCP06K0}, which exhibits a median standardized residual of $-3.29$ under $\mathcal H_{\rm C}$. Approximately $6\%$ of replicated 50-source radio samples produce a maximum absolute standardized residual at least this extreme under either $\mathcal H_{\rm C}$ or $\mathcal H_{\rm O}$. Omitting this pair as an influence check shifts the endpoint $\epsilon_1$ medians by only $+0.03$~mag (to $-0.15$ and $-0.78$~mag, respectively); we retain all 87 pairs in our primary results and provide probe-specific quadratic, extreme-value, and redshift-trend predictive summaries in the electronic tables.

\subsection{Conditional-Design Injection and Recovery Simulations}\label{sec:mocks}
To assess parameter recovery, pooled bias, and interval coverage for our seven-parameter hierarchical inference pipeline under $\mathcal H_{\rm C}$, we perform 48 conditional-design Monte Carlo injection and recovery simulations holding the observed 87-pair assignment, redshifts, and \pantheon\ covariance matrix fixed. We test three injected science truth points, $(\epsilon_1, \eta_0) = (0,0)$, $(0.3, 0.15)$, and $(-0.3, -0.1)$, with 16 independent realizations per point (an initial 8 realizations per point were extended by a further 8 per point after inspecting the first 24 results to reduce binomial sampling noise; the extension used the same generation and fitting protocol, and all 48 realizations were retained). In each realization, we fix $M_B^0 = -19.25$~mag, $s_{\rm CRS} = 0.44$~mag, and $s_{\rm GC} = 0.15$~mag, draw $l_m$ and $\delta_{\rm cal,GC}$ independently from their priors, draw latent cluster offsets $\delta\mu_i$ from eq.~(\ref{eq:latent}), and add correlated Gaussian noise from $\mathbf{C}$. Each synthetic dataset is fitted freely for all seven global parameters and 37 latent cluster offsets using the identical MCMC pipeline until $\widehat{R} < 1.01$.

\begin{table}[tbp]
\footnotesize
\caption{Parameter recovery summary for the two primary science parameters across 48 conditional-design simulation realizations under $\mathcal H_{\rm C}$}\label{tab:recovery}
\begin{tabular*}{\textwidth}{@{\extracolsep{\fill}}lcc}
\toprule
Diagnostic quantity & $\epsilon_1$ (mag) & $\eta_0$\\\midrule
Mean (median $-$ truth) & $+0.058\pm0.046$ & $-0.007\pm0.016$\\
68\% empirical coverage & $29/48$ ($60.4\%$) & $33/48$ ($68.8\%$)\\
Wilson 95\% range (68\%) & $[0.463,0.730]$ & $[0.547,0.801]$\\
95\% empirical coverage & $45/48$ ($93.8\%$) & $43/48$ ($89.6\%$)\\
Wilson 95\% range (95\%) & $[0.832,0.979]$ & $[0.778,0.955]$\\
\bottomrule
\end{tabular*}
\tablecomments{Uncertainties on the mean recovery offset are Monte Carlo standard errors across the 48 realizations. Wilson 95\% binomial intervals quantify the finite-realization sampling range around the empirical coverage fractions.}
\end{table}

\begin{figure}[tbp]\centering
\includegraphics[width=.92\textwidth]{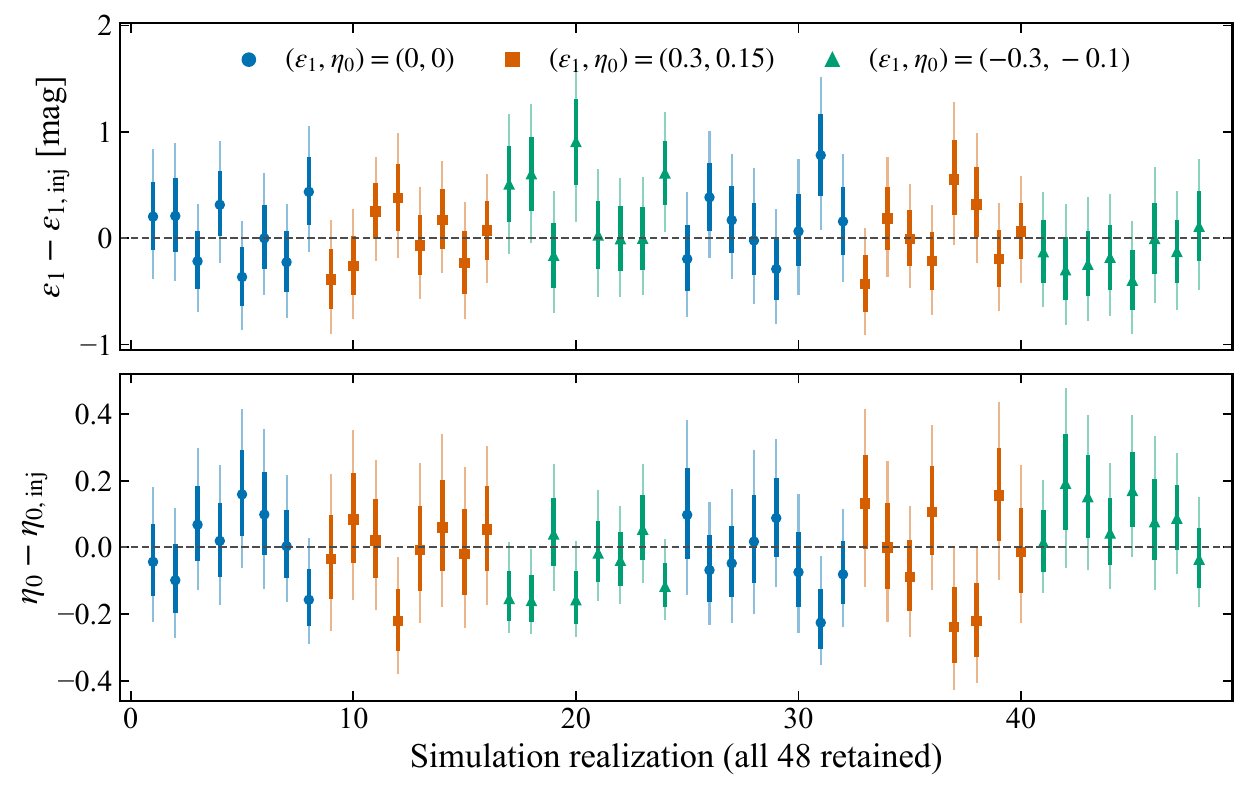}
\caption{Realization-by-realization recovery residuals (posterior median minus injected truth) for $\epsilon_1$ (upper panel) and $\eta_0$ (lower panel) across all 48 conditional-design simulations under $\mathcal H_{\rm C}$. Thick and thin vertical bars denote central 68\% and 95\% posterior intervals. Blue circles, orange squares, and green triangles denote injected $(\epsilon_1,\eta_0)=(0,0)$, $(0.3,0.15)$, and $(-0.3,-0.1)$, respectively.}\label{fig:mocks}
\end{figure}

Table~\ref{tab:recovery} and Figure~\ref{fig:mocks} summarize the recovery performance. Across all 48 realizations, the pooled mean recovery offsets ($+0.058 \pm 0.046$~mag for $\epsilon_1$ and $-0.007 \pm 0.016$ for $\eta_0$) are statistically consistent with zero, and the nominal 68\% and 95\% coverage levels lie within the corresponding Wilson 95\% binomial intervals computed from the observed coverage counts for $\epsilon_1$ and $\eta_0$. Appendix~\ref{app:coverage} (Figure~\ref{fig:coverage}) displays the empirical coverage across all seven parameters (for the fixed scatter truths used in this mixed simulation design, the 68\% interval for $s_{\rm GC}$ covers its truth in $45/48$ realizations, indicating overcoverage, while those for $l_m$ and $\delta_{\rm cal,GC}$ cover in $28/48$ each). These finite tests are conditional on the fixed assignment, redshifts, covariance, scatter truths, catalog-error proxy, and $\mathcal H_{\rm C}$ response; they do not assess free-$a$ inference, mis-specified propagation laws, matching selection, or raw SZ/X-ray data reduction.

\section{Discussion}\label{sec:discussion}

\subsection{Physical Complementarity and Relation to Earlier Studies}\label{sec:hu2026a}
The SZ/X-ray duality scaling~\cite{Uzan2004,Holanda2012AA,Holanda2012} and the proposal to combine radio quasars with lower-redshift galaxy clusters~\cite{LiLin2018} precede this work, while our methodological matching lineage across five earlier studies is summarized in appendix~\ref{app:lineage} (Table~\ref{tab:works}; simulation comparisons between global \milp\ assignment and local estimators are presented separately in Hu et al.~\cite{Hu2026Matcher}). Our specific scientific contribution is establishing the analytical and empirical identifiability conditions for separating \snia\ evolution from distance-duality violations within a unified cross-probe \pantheon\ covariance likelihood, across continuous and decoupled X-ray responses as well as alternative duality laws.

Our earlier cluster study~\cite{Hu2026Cluster} fitted supernova luminosity evolution and a duality departure using a baseline sample of 38 SZ/X-ray clusters and also examined an extension with four DESI BAO measurements of $D_M/r_d$, treating $r_d$ either as free or with a Gaussian Planck prior. That extension provided additional geometric leverage but only modestly improved the evolution--duality constraints. Figure~\ref{fig:groups} reproduces the archived cluster-only baseline, not the BAO-augmented fit; its prior bounds and asymmetric-error conventions are specified in the figure caption and appendix~\ref{app:earlier}.

In that earlier analysis, both the reported cluster distances and the BAO-derived geometric distances entered the same optical distance-duality transformation. The cluster mean model therefore corresponds mathematically to $\mathcal H_{\rm O}$ in our notation, and both probe comparisons share the same leading-order evolution--duality response near $\eta_0=0$ for a common linear basis, explaining why adding purely geometric BAO points did not break the collinearity. Incorporating the $\eta_X^2$ SZ/X-ray cluster scaling alongside a purely geometric ruler (such as high-redshift VLBI radio sources or BAO) yields opposing local slopes under $\mathcal H_{\rm C}$ (eq.~(\ref{eq:directions})), whereas setting $\eta_X=1$ ($\mathcal H_{\rm O}$) restores the rank-one degeneracy locally at the null for the common linear basis on the exact same observations (section~\ref{sec:optical}). Matching optimization alone does not explain this difference: reoptimizing the earlier 38-cluster candidate graph yields the same maximum cardinality and minimum total squared mismatch as its greedy selection (appendix~\ref{app:earlier}).

\subsection{Redshift Coverage, Calibration, and Model Limitations}
Adding galaxy clusters extends our geometric anchor coverage down to $z_{\rm anchor,min} = 0.142$ (compared with $z_{\rm anchor,min} = 0.462$ for CRS alone), providing low-to-intermediate redshift leverage. Nevertheless, localized transitions in the effective \snia\ absolute magnitude that complete below $z = 0.142$ (e.g., at $z \lesssim 0.01$--$0.1$~\cite{Liu2024}) shift all higher-redshift supernovae by a uniform offset and remain absorbed into the fitted intercept $M_B^0$.

Furthermore, our joint constraints remain conditional on the empirical redshift stability of the VLBI compact radio ruler~\cite{Cao2017}, the spherical hydrostatic-equilibrium cluster model and error budget of the SZ/X-ray cluster sample~\cite{Bonamente2006}, and the smooth redshift parameterizations tested in section~\ref{sec:forms}. While our empirical dispersion parameters ($s_{\rm CRS}, s_{\rm GC}$) absorb unmodeled random source-to-source scatter, they cannot correct a coherent redshift-dependent drift in ruler size or cluster morphology, as quantified by our single-axis radio- and cluster-drift tests in section~\ref{sec:forms}. Most importantly, as demonstrated by our independent X-ray response and joint drift tests in sections~\ref{sec:scan} and \ref{sec:forms}, a coherent cluster drift adds $\gamma z_{\rm GC}$ to the cluster mean, so the leading inter-probe slope contrast constrains $2K D_X - \gamma$; our quoted constraint on $D_X$ assumes no such drift, and under a shared linear basis without an external relation linking $\eta_X(z)$ and $\eta_{\rm opt}(z)$ (together with standard SZ/CMB scaling), these 87 pairs leave supernova evolution, optical attenuation, and X-ray/microwave propagation underdetermined.

\section{Conclusions}\label{sec:conclusion}
We have investigated the physical and observational conditions required to separate \snia\ luminosity evolution from cosmic distance-duality violations by jointly assigning 38 SZ/X-ray galaxy clusters and 120 VLBI compact radio sources to the \pantheon\ compilation without reusing supernova records, obtaining a globally optimal sample of 87 pairs (37GC+50CRS). Retaining the full $87\times 87$ supernova covariance across both probes and marginalizing over asymmetric cluster distance uncertainties, probe-specific empirical residual dispersions, and calibration priors, we arrive at four principal conclusions:

(1) Under a common optical and X-ray duality response ($\mathcal H_{\rm C}: \eta_X = \eta_{\rm opt} = 1+\eta_0 z$) and standard SZ/plasma scaling, galaxy clusters and compact radio sources exhibit opposite first-order dependencies on $\eta_0$ ($q_{\rm GC} \simeq \epsilon_1 - K\eta_0$ vs.\ $q_{\rm CRS} \simeq \epsilon_1 + K\eta_0$). Intersecting these ridges removes first-order collinearity and yields $\epsilon_1 = -0.180_{-0.267}^{+0.279}$~mag and $\eta_0 = 0.094_{-0.114}^{+0.124}$ ($\rho_{\epsilon\eta} = -0.754$), localized well inside the prior boundaries.

(2) Separation depends critically on the cross-band propagation assumption. Holding the X-ray cluster response fixed ($\mathcal H_{\rm O}: \eta_X = 1$) on the identical 87 pairs aligns the cluster slope with the radio sample and restores a broad degeneracy ($\epsilon_1 = -0.811_{-0.478}^{+0.927}$~mag, $\eta_0 = 0.609_{-0.657}^{+0.705}$, $\rho_{\epsilon\eta} = -0.894$). Allowing an independent X-ray duality slope ($\eta_X = 1 + D_X z$) directly constrains $D_X = 0.125$ (95\% $[-0.092, 0.366]$) via the inter-probe contrast (assuming negligible coherent cluster-scale drift, as the contrast constrains $2K D_X - \gamma$) while leaving $\epsilon_1$ and optical duality strongly degenerate ($\epsilon_1 = -0.97$~mag, $\sigma = 0.70$~mag, $\rho = -0.893$). Similarly, scanning $\eta_X = \eta_{\rm opt}^a$ ($0 \le a \le 1$) and marginalizing over uniform $a$ yields $\epsilon_1 = -0.70$~mag (95\% $[-1.58, 0.66]$); under the baseline priors, our nuisance-marginalized decomposition shows that the low-$a$ peak is dominated by the nearly sixfold expansion of the effective two-dimensional $(\epsilon_1, \eta_0)$ area rather than peak-fit gains ($2\Delta\ln L_{\rm marg}^{\max}$ varies by $\approx 0.93$ and reaches $\approx 1.38$ on the 43-point scanned grid), consistent with posterior predictive tail probabilities of $0.36$--$0.39$ across both endpoints and the exact null.

(3) Under an exact-degeneracy exponential duality law $\eta_{\rm opt}(z)=(1+D)^z$, the $\mathcal H_{\rm O}$ uncertainty expands to $\sigma(\epsilon_1)=1.00$~mag ($\rho=-0.963$) whereas $\mathcal H_{\rm C}$ retains nearly unchanged precision ($\epsilon_1 = -0.183$~mag, $\sigma = 0.286$~mag), demonstrating that $\mathcal H_{\rm C}$ separation does not rely on curvature in the optical magnitude term. Varying cluster calibration priors, random-variance budgets, asymmetric-error prescriptions, or complete-cluster matching (38GC+49CRS) shifts the $\mathcal H_{\rm C}$ evolution median by at most $0.103$~mag ($\approx 0.37\sigma$), and positive lognormal radio-error proxies, high-error source checks, or flat $l_m$ priors shift $\epsilon_1$ by at most $0.032$~mag relative to the primary fit (compared with $0.16$~mag for a high-redshift slope break and $0.631$~mag between $\mathcal H_{\rm C}$ and $\mathcal H_{\rm O}$). Linear and logarithmic redshift laws yield consistent $\mathcal H_{\rm C}$ amplitudes at $z=1$, while restricting anchor redshifts to $0.462 \le z_{\rm anchor} \le 0.826$ widens $\sigma(E)$ from $0.28$ to $0.95$~mag. Across 48 conditional-design simulations under $\mathcal H_{\rm C}$, pooled recovery biases ($+0.058 \pm 0.046$~mag for $\epsilon_1$ and $-0.007 \pm 0.016$ for $\eta_0$) and empirical coverages for $(\epsilon_1, \eta_0)$ are consistent with nominal levels.

(4) Assuming exact distance duality ($\eta_0 \equiv 0$), the 50 matched CRS alone constrain $\epsilon_1 = -0.025_{-0.207}^{+0.208}$~mag over anchor redshifts $0.462 \le z_{\rm anchor} \le 2.198$ (paired supernovae $0.462 \le z_{\rm SN} \le 2.261$), consistent with constant standardized \snia\ luminosity. Across all tested joint models, the observations remain compatible with both constant standardized \snia\ luminosity and exact cosmic distance duality.

\appendix

\section{Additional Diagnostics and Methodological Details}

\subsection{Seven-Parameter Asymmetric-Error Controls}\label{app:asym}
\begin{figure}[tbp]\centering
\includegraphics[width=.92\textwidth]{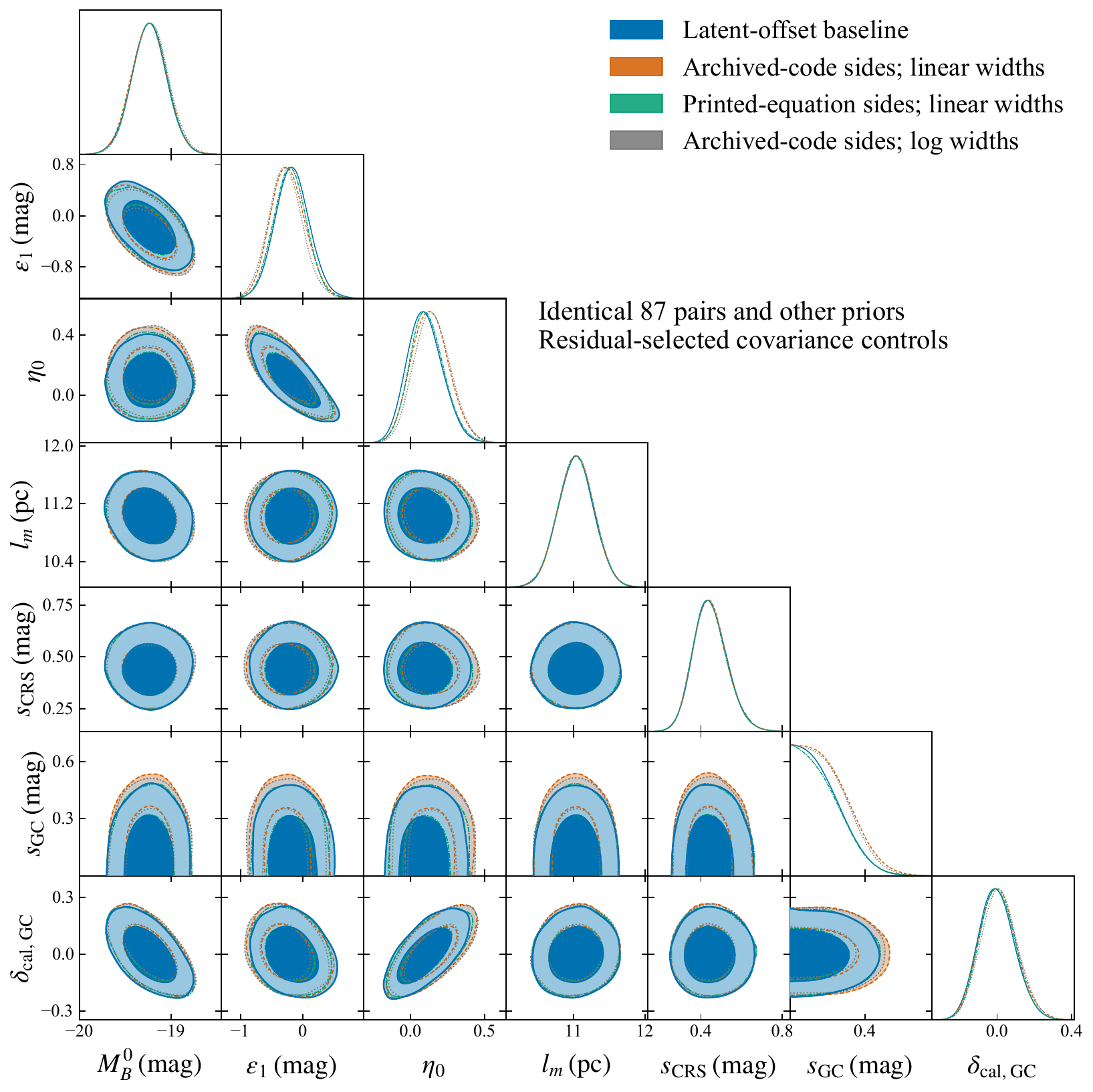}
\caption{Seven-parameter posterior comparison across asymmetric cluster-error prescriptions on the identical 87-pair dataset under $\mathcal H_{\rm C}$. Blue: primary normalized latent-offset model; orange: archived-code error sides with linear propagated widths; green: printed-equation error sides with linear propagated widths; grey: archived-code error sides with logarithmic endpoint widths. Contours enclose 68\% and 95.45\% posterior mass.}\label{fig:asym}
\end{figure}
Figure~\ref{fig:asym} displays the full seven-parameter posterior distributions for the baseline normalized latent-offset model (eq.~(\ref{eq:latent})) alongside the three piecewise residual-sign-selected asymmetric cluster-error controls evaluated in section~\ref{sec:asymmetric} and Table~\ref{tab:sensitivity}. Both ruler and cluster calibrations ($l_m$ and $\delta_{\rm cal,GC}$) and probe-specific empirical dispersions ($s_{\rm CRS}$ and $s_{\rm GC}$) are marginalized in every curve.

\subsection{Empirical Coverage across All Seven Parameters}\label{app:coverage}
\begin{figure}[tbp]\centering
\includegraphics[width=.84\textwidth]{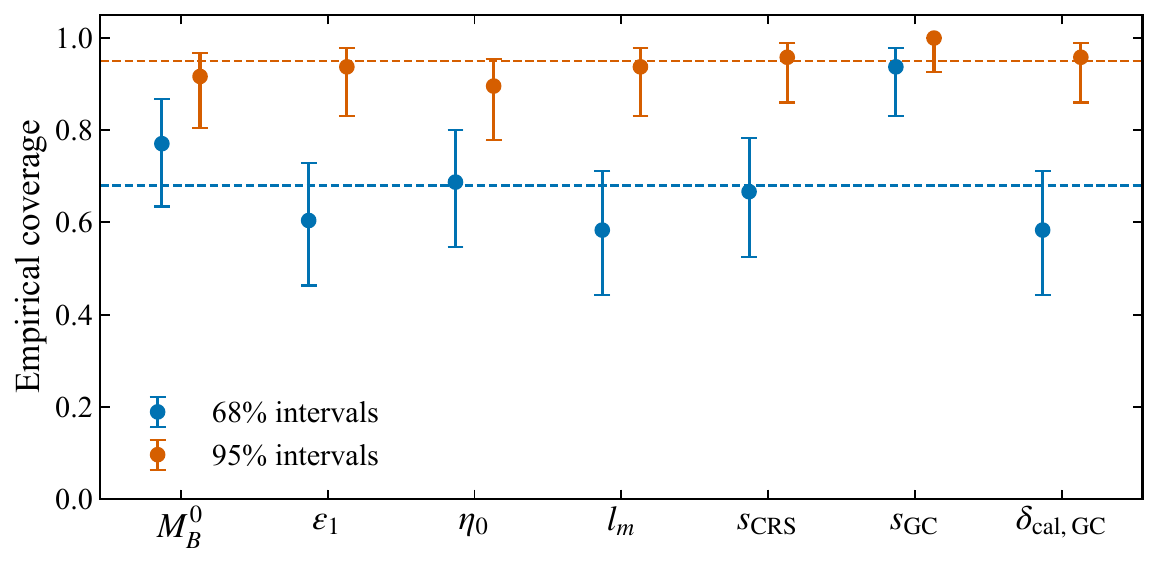}
\caption{Empirical 68\% (blue circles) and 95\% (orange circles) coverage fractions across all 48 conditional-design simulation realizations under $\mathcal H_{\rm C}$ for each of the seven global parameters, with vertical bars indicating Wilson 95\% binomial confidence intervals. Horizontal dashed lines mark the nominal 68\% and 95\% levels.}\label{fig:coverage}
\end{figure}
Figure~\ref{fig:coverage} presents the empirical 68\% and 95\% coverage fractions and Wilson 95\% binomial intervals for all seven global parameters across the 48 conditional-design injection and recovery realizations described in section~\ref{sec:mocks}.

\subsection{Reproduction of the Earlier Cluster Comparison}\label{app:earlier}
To generate the reference grey contour in Figure~\ref{fig:groups}, we reproduced the 38-cluster analysis from our archived implementation of Hu et al.~\cite{Hu2026Cluster}, which imposes uniform priors $\epsilon_1,\eta_0\in[-1,1]$ and assigns the lower cluster distance uncertainty $\sigma_{D,-}$ when $m_B^{\rm corr} - \mu_{\rm model} > 0$ (whereas the published text specifies $\eta_0\in[-2,2]$ and the opposite error side in its eq.~(6); switching the error-side convention shifts the earlier $M_B^0$ median by $\approx 0.12$~mag). Reconstructing that 38-cluster candidate graph yields 1947 admissible edges with a certified maximum cardinality of 38 pairs and a minimum cumulative squared mismatch $\sum r_{ij}^2 = 0.0014138792$, both of which were already attained by the earlier greedy selection. The reproduced contour serves solely as a visual comparison and never enters the present joint likelihood.

\subsection{Redshift-Law Matrix, Extended Diagnostics, and Quasi-Monte Carlo Integration}\label{app:matrix}
\begin{table}[tbp]
\footnotesize
\caption{Joint fits at the two response endpoints for three evolution and three optical duality laws. Entries show the median and central 68\% interval for the change in absolute magnitude at $z=1$ and for the dimensionless duality departure there}\label{tab:matrix}
\begin{tabular*}{\textwidth}{@{\extracolsep{\fill}}llcccc}
\toprule
 & & \multicolumn{2}{c}{$\mathcal H_{\rm C}$} & \multicolumn{2}{c}{$\mathcal H_{\rm O}$}\\\cline{3-4}\cline{5-6}
Evolution & Duality & $E$ (mag) & $D$ & $E$ (mag) & $D$\\\midrule
Fixed & Fixed & $0$ (fixed) & $0$ (fixed) & $0$ (fixed) & $0$ (fixed)\\
Fixed & Linear & $0$ (fixed) & $0.04\,[-0.03,0.11]$ & $0$ (fixed) & $0.01\,[-0.07,0.11]$\\
Fixed & Log & $0$ (fixed) & $0.05\,[-0.03,0.14]$ & $0$ (fixed) & $0.03\,[-0.08,0.16]$\\
Linear & Fixed & $-0.01\,[-0.19,0.17]$ & $0$ (fixed) & $-0.01\,[-0.19,0.17]$ & $0$ (fixed)\\
Linear & Linear & $-0.18\,[-0.44,0.10]$ & $0.09\,[-0.02,0.22]$ & $-0.81\,[-1.29,0.11]$ & $0.61\,[-0.05,1.31]$\\
Linear & Log & $-0.14\,[-0.37,0.09]$ & $0.10\,[-0.01,0.21]$ & $-0.45\,[-0.89,0.27]$ & $0.39\,[-0.14,1.03]$\\
Log & Fixed & $0.01\,[-0.23,0.25]$ & $0$ (fixed) & $0.01\,[-0.23,0.25]$ & $0$ (fixed)\\
Log & Linear & $-0.15\,[-0.48,0.20]$ & $0.07\,[-0.03,0.18]$ & $-1.37\,[-1.94,-0.06]$ & $0.91\,[0.03,1.65]$\\
Log & Log & $-0.13\,[-0.43,0.17]$ & $0.08\,[-0.02,0.19]$ & $-0.86\,[-1.44,0.29]$ & $0.64\,[-0.11,1.44]$\\
\bottomrule
\end{tabular*}
\tablecomments{With exact optical duality the two X-ray prescriptions coincide. Rows with a logarithmic basis use $\ln(1+z)/\ln 2$. Central 95\% intervals, nuisance-parameter summaries, and replicate diagnostics accompany the machine-readable results.}
\end{table}

\begin{table}[tbp]
\scriptsize
\setlength{\tabcolsep}{2.5pt}
\caption{Extended diagnostic suite from randomized quasi-Monte Carlo integration (4 scrambled Sobol replicates of $2^{15}$ proposals each; minimum ESS $12\,955$). Here $E=\Delta M_B(1)$, $D=\eta_{\rm opt}(1)-1$, $\sigma$ denotes marginal posterior standard deviation, and $\rho_{\epsilon D}$ is the correlation between $E$ and $D$.}\label{tab:extdiag}
\begin{tabular*}{\textwidth}{@{\extracolsep{\fill}}lccccc@{}}
\toprule
Diagnostic specification & $E$ med.\ (mag) & $\sigma(E)$ (mag) & $D$ med. & $\sigma(D)$ & $\rho_{\epsilon D}$\\\midrule
Baseline linear reference ($\mathcal H_{\rm C}$, QMC) & $-0.179$ & $0.277$ & $0.094$ & $0.119$ & $-0.754$\\
Baseline linear reference ($\mathcal H_{\rm O}$, QMC) & $-0.810$ & $0.703$ & $0.608$ & $0.604$ & $-0.894$\\
Free response exponent $a\sim\mathcal U(0,1)$ & $-0.697$ & $0.582$ & $0.473$ & $0.549$ & $-0.893$\\
Indep.\ X-ray slope $D_X$ (shared domain; $D_X=0.125\pm0.117$) & $-0.973$ & $0.696$ & $0.822$ & $0.638$ & $-0.893$\\
Indep.\ X-ray slope $D_X$ (cluster pos.; $D_X=0.125\pm0.117$) & $-0.977$ & $0.697$ & $0.823$ & $0.639$ & $-0.894$\\
Indep.\ $D_X$ + GC drift ($\sigma_\gamma=0.25$~mag; $D_X=0.127\pm0.133$) & $-0.973$ & $0.696$ & $0.821$ & $0.639$ & $-0.893$\\
Indep.\ $D_X$ + GC drift ($\sigma_\gamma=0.50$~mag; $D_X=0.132\pm0.171$) & $-0.970$ & $0.696$ & $0.818$ & $0.639$ & $-0.894$\\
Exponential duality $\eta_{\rm opt}=(1+D)^z$, $\mathcal H_{\rm C}$ & $-0.183$ & $0.286$ & $0.088$ & $0.117$ & $-0.775$\\
Exponential duality $\eta_{\rm opt}=(1+D)^z$, $\mathcal H_{\rm O}$ & $-1.254$ & $1.002$ & $0.780$ & $0.706$ & $-0.963$\\
Exponential duality $\eta_{\rm opt}=(1+D)^z$, free $a$ & $-0.731$ & $0.836$ & $0.393$ & $0.600$ & $-0.959$\\
$\mathcal H_{\rm C}$, wider radio ruler prior ($\sigma_{l_m}=1.0$~pc) & $-0.178$ & $0.279$ & $0.092$ & $0.127$ & $-0.743$\\
$\mathcal H_{\rm C}$, flat radio ruler prior $l_m\sim\mathcal U(5,20)$~pc & $-0.165$ & $0.292$ & $0.072$ & $0.162$ & $-0.716$\\
$\mathcal H_{\rm C}$, positive lognormal radio error proxy $\operatorname{asinh}(d\theta/\theta)$ & $-0.180$ & $0.277$ & $0.093$ & $0.119$ & $-0.753$\\
$\mathcal H_{\rm C}$, omit 2 CRS with $d\theta/\theta>50\%$ & $-0.180$ & $0.277$ & $0.095$ & $0.119$ & $-0.754$\\
$\mathcal H_{\rm C}$, omit 5 CRS with $d\theta/\theta>20\%$ & $-0.148$ & $0.269$ & $0.115$ & $0.122$ & $-0.773$\\
$\mathcal H_{\rm C}$, omit fixed $10\%$ radio floor (free $s_{\rm CRS}$) & $-0.178$ & $0.277$ & $0.093$ & $0.119$ & $-0.754$\\
$\mathcal H_{\rm C}$, heliocentric $(1+z_{\rm HEL})$ supernova prefactor & $-0.179$ & $0.277$ & $0.094$ & $0.119$ & $-0.754$\\
$\mathcal H_{\rm C}$, cluster drift $\gamma z_{\rm GC}$ ($\sigma_\gamma=0.25$~mag) & $-0.188$ & $0.303$ & $0.098$ & $0.136$ & $-0.793$\\
$\mathcal H_{\rm C}$, cluster drift $\gamma z_{\rm GC}$ ($\sigma_\gamma=0.50$~mag) & $-0.213$ & $0.369$ & $0.113$ & $0.180$ & $-0.853$\\
\bottomrule
\end{tabular*}
\tablecomments{All rows retain the correlated $87\times 87$ (or unrematched subset) \pantheon\ covariance and two-piece latent cluster offsets. In the two joint $(D_X, \gamma)$ rows, the effective slope contrast $D_X - \gamma/(2K)$ retains $\sigma = 0.117$ and $0.119$ ($\rho_{D_X\gamma} = +0.470$ and $+0.724$). Full quantile tables accompany the ancillary analysis package (\texttt{analysis/extended\_diagnostics.py}).}
\end{table}

Table~\ref{tab:matrix} reports posterior medians and 68\% intervals for the $z=1$ pivot amplitudes $(E, D)$ defined in section~\ref{sec:forms}, and Table~\ref{tab:extdiag} summarizes the independent X-ray response, exponential duality, and radio/cluster sensitivity diagnostics discussed in sections~\ref{sec:scan} and \ref{sec:robustness}. All extended model configurations are evaluated numerically via randomized quasi-Monte Carlo importance integration retaining the unapproximated correlated likelihood (spanning $7+37=44$ dimensions for baseline fixed-$a$ two-channel fits, $45$ dimensions when $a$ or $D_X$ is free, $46$ dimensions when $D_X$ and $\gamma$ are varied jointly, and $7+13=20$ dimensions for the shared-redshift subset). Four independently scrambled Sobol sequences of $2^{15}=32768$ points each propose $(s_{\rm CRS}, s_{\rm GC}, D)$ and, when active, $a$ or $D_X$; conditioned on those draws, $(M_B^0, E, u_R, g_C)$ and optional linear slope-break or drift parameters are proposed from an analytical Gaussian approximation built from the diagonal variances, while each cluster offset $\delta\mu_i$ is drawn from its exact two-piece conditional density under diagonal noise. Importance weights restore the full correlated $87\times 87$ Gaussian likelihood, physical calibration priors with Jacobians, parameter bounds, and two-piece cluster offset densities without approximation in the target-to-proposal density ratio. Across all 44 redshift-law and response-scan configurations and 24 extended diagnostic configurations, the minimum pooled importance effective sample size exceeds $8400$ ($12\,955$ in Table~\ref{tab:extdiag}), the maximum standard error of any science-parameter median across the four scrambles is below $0.005$, and the two linear endpoints agree with our archived MCMC medians to within $0.0033$~mag in $\epsilon_1$ and $0.0015$ in $\eta_0$ (archived MCMC chains are retained for the primary Table~\ref{tab:priors}--\ref{tab:sensitivity} estimates). The same conditional-proposal engine evaluates the 42-dimensional nuisance-marginalized likelihood $L_{\rm marg}(\epsilon_1, \eta_0 \mid a)$ in Figure~\ref{fig:scan}, with a replicate scramble standard error of $\approx 0.0013$ in $\ln L_{\rm marg}$ at fixed $(\epsilon_1, \eta_0, a)$ near the peak and agreement within $0.0033$ in log-integral against 24-node Gauss--Legendre quadrature.

\subsection{Methodological Lineage of Distance-Matching Applications}\label{app:lineage}
Building on the fractional-distance matching criterion of Zhou et al.~\cite{Zhou2021Distance}, Table~\ref{tab:works} compares five earlier distance-matching applications~\cite{Hu2023Lens,Hu2023Magnitude,Hu2026Cluster,Hu2026Curvature,Hu2026Anisotropy} with the present joint analysis in terms of parent and matched samples, mismatch distributions, optimization objectives, and scientific scope.

\begin{table}[tbp]
\scriptsize
\setlength{\tabcolsep}{4pt}
\caption{Comparison of five earlier distance-matching applications with the present joint analysis}\label{tab:works}
\begin{tabular*}{\textwidth}{@{\extracolsep{\fill}}lllll}
\toprule
\parbox[t]{.115\textwidth}{\raggedright Study} &
\parbox[t]{.185\textwidth}{\raggedright Parent / \allowbreak matched samples \& matching rate} &
\parbox[t]{.185\textwidth}{\raggedright $r_{ij}$ distribution ($\min / \allowbreak \mathrm{med} / \allowbreak \max$)} &
\parbox[t]{.19\textwidth}{\raggedright Solver \& objective} &
\parbox[t]{.21\textwidth}{\raggedright Scientific question \& conclusion}\\\midrule
\parbox[t]{.115\textwidth}{\raggedright Hu~\cite{Hu2023Lens}} &
\parbox[t]{.185\textwidth}{\raggedright 128 eligible SGLS (158 parent); 92 SN matches ($71.9\%$); 109 QSO matches ($85.2\%$), 88 after cuts ($68.8\%$)} &
\parbox[t]{.185\textwidth}{\raggedright $r_{ij} \le 0.05$ ($\Omega_m=0.31$); quantiles not reported in paper} &
\parbox[t]{.19\textwidth}{\raggedright $\min\sum(\Delta z)^2$ within distance window; solver/certificate not reported} &
\parbox[t]{.21\textwidth}{\raggedright Lens-density slope evolution under exact CDDR}\\[6pt]
\parbox[t]{.115\textwidth}{\raggedright Hu et al.~\cite{Hu2023Magnitude}} &
\parbox[t]{.185\textwidth}{\raggedright 205 SGLS; 1048 Pantheon SNe; 120 matches ($58.5\%$)} &
\parbox[t]{.185\textwidth}{\raggedright $r_{ij} \le 0.05$ ($\Omega_m=0.31$); quantiles not reported in paper} &
\parbox[t]{.19\textwidth}{\raggedright $\min\sum(\Delta z)^2$ within 5\% window; global uniqueness not established} &
\parbox[t]{.21\textwidth}{\raggedright SN luminosity evolution from lenses under exact CDDR}\\[6pt]
\parbox[t]{.115\textwidth}{\raggedright Hu et al.~\cite{Hu2026Cluster}} &
\parbox[t]{.185\textwidth}{\raggedright 38 GC; 1701 SN records; 38/38 ($100\%$) at 5\%, 37/38 ($97.4\%$) at 3\%} &
\parbox[t]{.185\textwidth}{\raggedright Reconstructed from public pairs: $0.0000145 / \allowbreak 0.001057 / \allowbreak 0.03046$} &
\parbox[t]{.19\textwidth}{\raggedright Greedy absolute distance-difference sorting; v1.1} &
\parbox[t]{.21\textwidth}{\raggedright Joint SN evolution and duality; 38-GC baseline (+BAO), $\mathcal H_{\rm O}$-type mean}\\[6pt]
\parbox[t]{.115\textwidth}{\raggedright Hu et al.~\cite{Hu2026Curvature}} &
\parbox[t]{.185\textwidth}{\raggedright 128 eligible SGLS; 1598 QSOs; 100 triplets ($78.1\%$), 200 distinct QSOs} &
\parbox[t]{.185\textwidth}{\raggedright Role mismatch $r_{ij} \le 0.05$ ($\Omega_m=0.31$); quantiles not tabulated in text} &
\parbox[t]{.19\textwidth}{\raggedright MILP: $\max N$ then $\min\sum r_{ij}^2$; global QSO uniqueness} &
\parbox[t]{.21\textwidth}{\raggedright Curvature via distance sum rule; GC distances anchor QSO intercept $\beta$}\\[6pt]
\parbox[t]{.115\textwidth}{\raggedright Hu et al.~\cite{Hu2026Anisotropy}} &
\parbox[t]{.185\textwidth}{\raggedright 130 SGLS; 1701 SN records; 107 lenses ($82.3\%$), 214 distinct CIDs} &
\parbox[t]{.185\textwidth}{\raggedright Role mismatch $r_{ij} \le 0.05$ ($\Omega_m=0.30$); quantiles not tabulated in text} &
\parbox[t]{.19\textwidth}{\raggedright MILP, v1.4.3~\cite{Hu2026Matcher}: $\max N$ then $\min\sum r_{ij}^2$; global CID uniqueness, full SN covariance} &
\parbox[t]{.21\textwidth}{\raggedright Tracer-profile and anisotropy sensitivity in aperture SGL dynamics under exact CDDR}\\[6pt]
\parbox[t]{.115\textwidth}{\raggedright This work (joint GC+CRS)} &
\parbox[t]{.185\textwidth}{\raggedright 158 anchors; 87 matches ($55.1\%$): 37/38 GC ($97.4\%$), 50/120 CRS ($41.7\%$)} &
\parbox[t]{.185\textwidth}{\raggedright All 87: $0.000014 / \allowbreak 0.002091 / \allowbreak 0.04582$; 37GC: $0.000014 / \allowbreak 0.000963 / \allowbreak 0.03500$; 50CRS: $0.000039 / \allowbreak 0.003014 / \allowbreak 0.04582$} &
\parbox[t]{.19\textwidth}{\raggedright Unified MILP, v1.4.3~\cite{Hu2026Matcher}: $\max N=87$, $\min\sum r_{ij}^2=0.008694$; full SN covariance} &
\parbox[t]{.21\textwidth}{\raggedright Joint SN evolution and duality across $\eta_X = \eta_{\rm opt}^a$, independent $D_X$, and alternative redshift laws}\\
\bottomrule
\end{tabular*}
\tablecomments{Published quantities are distinguished from statistics reconstructed from available matched catalogs. A stated minimization objective in earlier work does not establish a certified global optimum. Source notes and matched-pair catalogs accompany the ancillary supporting files.}
\end{table}

\clearpage
\paragraph{Data and code availability.}
The \pantheon\ supernova compilation and covariance matrix are publicly available from the official data release~\cite{Scolnic2022,Brout2022}; the compact radio source and galaxy cluster catalogs are published in Cao et al.~\cite{Cao2017} and Bonamente et al.~\cite{Bonamente2006}. The archived CRS-only release \href{https://github.com/HUJIAN0000/SNIa-Evolution-CDDR/releases/tag/v1.1}{SNIa-Evolution-CDDR v1.1} provides the earlier single-probe inputs and chains, and \href{https://github.com/HUJIAN0000/CosmoMatcher/releases/tag/v1.4.3}{CosmoMatcher v1.4.3}~\cite{Hu2026Matcher} provides the bipartite catalog-assignment solver. The baseline endpoint joint-analysis code, observational input snapshots, matched samples, machine-readable reference results, and reproducibility settings are archived as \href{https://github.com/HUJIAN0000/SNIa-Evolution-CDDR/releases/tag/v2.0.0}{SNIa-Evolution-CDDR v2.0.0} at Zenodo (\href{https://doi.org/10.5281/zenodo.24114934}{doi:10.5281/zenodo.24114934}). The supplementary analysis package accompanying this preprint (distributed as arXiv ancillary files and electronic supporting material for JCAP) extends that archived release with the complete code, aligned inputs, and numerical outputs for the continuous-response scan, nuisance-marginalized peak/area decomposition, independent X-ray response and joint cluster-drift tests, exponential duality and calibration/error stress tests, $3\times 3$ redshift-law matrix, posterior predictive checks, and matched-sample comparison tables. Software used includes CosmoMatcher v1.4.3~\cite{Hu2026Matcher}, cosmo\_tools (author-supplied), emcee~\cite{ForemanMackey2013}, GetDist~\cite{Lewis2019}, NumPy~\cite{Harris2020}, SciPy~\cite{Virtanen2020}, Pandas~\cite{McKinney2010}, and Matplotlib~\cite{Hunter2007}.

\acknowledgments
This work was supported by the National Natural Science Foundation of China (Grant No.\ 12563004), the Yunnan Provincial Science and Technology Department (Grant No.\ 202501BA070001-064), the Yunnan Basic Research Projects (Grant No.\ 202501AT070439), the Local Universities Joint Special Project--General Project (Grant No.\ 202301A0070247) under the Basic Research Program, the Fundamental Research Funds for the Central Universities (No. xzy012026061), and Project funded by China Postdoctoral Science Foundation (No. 2026M793512).

\end{document}